\documentclass[11pt,a4paper]{article}
\usepackage[T1]{fontenc}
\usepackage{lmodern,microtype}
\usepackage{fullpage}
\usepackage{amsmath,amssymb,amsthm}
\usepackage{thmtools}
\usepackage[most]{tcolorbox}
\usepackage{tikz}
\usepackage{float}
\usetikzlibrary{arrows.meta}
\definecolor{opBlue}{RGB}{36,91,145}
\definecolor{opOrange}{RGB}{180,86,26}
\usepackage{multicol}
\usepackage{booktabs}
\usepackage{array}
\usepackage[normalem]{ulem}
\usepackage{tablefootnote}

\tikzset{
 advvertex/.style={circle,fill=opBlue,inner sep=2.4pt},
 advmatched/.style={very thick,opOrange,densely dashed},
 advforest/.style={thick,opBlue},
 advextra/.style={thick,black!65,dotted},
 advregion/.style={rounded corners,fill=opBlue!7,draw=opBlue!45},
 advnote/.style={font=\small,align=center}
}

\usepackage{hyperref, cleveref}
\hypersetup{
    colorlinks=true,
    linkcolor=blue,
    filecolor=magenta,
    urlcolor=cyan,
    citecolor=magenta,
}

\newtheorem{theorem}{Theorem}[section]
\newtheorem{lemma}[theorem]{Lemma}
\newtheorem{proposition}[theorem]{Proposition}
\newtheorem{corollary}[theorem]{Corollary}
\newtheorem{definition}[theorem]{Definition}
\newtheorem{remark}[theorem]{Remark}
\newtheorem{observation}[theorem]{Observation}

\crefname{theorem}{theorem}{theorems}
\Crefname{theorem}{Theorem}{Theorems}

\crefname{lemma}{lemma}{lemmas}
\Crefname{lemma}{Lemma}{Lemmas}

\crefname{observation}{observation}{observations}
\Crefname{observation}{Observation}{Observations}

\crefname{proposition}{proposition}{propositions}
\Crefname{proposition}{Proposition}{Propositions}

\crefname{corollary}{corollary}{corollaries}
\Crefname{corollary}{Corollary}{Corollaries}

\crefname{definition}{definition}{definitions}
\Crefname{definition}{Definition}{Definitions}

\crefname{remark}{remark}{remarks}
\Crefname{remark}{Remark}{Remarks}

\newcommand{\qna}{q_{\mathrm{na}}}
\newcommand{\qad}{q_{\mathrm{ad}}}
\newcommand{\ceil}[1]{\left\lceil #1\right\rceil}

\title{The Query Complexity of Point Placement on the Line}
\author{
Nikhil S. Mande\thanks{
University of Liverpool, United Kingdom.
\texttt{mande@liverpool.ac.uk}}
\and
Joe Morris\thanks{
University of Liverpool, United Kingdom.
\texttt{J.L.Morris3@liverpool.ac.uk}}
\and
Anish Mukherjee\thanks{
University of Liverpool, United Kingdom.
\texttt{anish.mukherjee@liverpool.ac.uk}}
}
\date{}

\begin{document}
\maketitle

\begin{abstract}
In the point placement problem on the line, an algorithm must reconstruct $n$ distinct labeled points, up to translation and reflection, by querying pairwise distances. Damaschke [Discrete Applied Mathematics, 2003] asked how many queries suffice when all pairs must be chosen in advance. For over two decades, his lower bound of $4n/3$ and upper bound of $8n/5$ remained the best known up to additive constants. We close the gap completely (including additive constants) by improving both the upper and the lower bound: for every $n\geq 3$, $\lceil 3(n-1)/2\rceil$ queries are necessary and sufficient. We also show that every nonadaptive query set that just identifies the two extreme labels suffices to reconstruct the entire placement.

For fully adaptive deterministic algorithms, we improve the state-of-the-art upper bound from $5n/4+O(\sqrt{n})$, due to Chin, Leung, Sung, and Yiu [WABI'07], to $11n/9+O(1)$. We also prove that every such adaptive deterministic algorithm requires at least $\lceil(9n-4)/8\rceil$ queries in the worst case. This is the first lower bound to rule out $n+o(n)$ deterministic queries even with an unrestricted number of rounds.
\end{abstract}

\begin{multicols}{2}[\section*{\contentsname}]
\makeatletter
\small
\@starttoc{toc}
\makeatother
\end{multicols}

\paragraph{AI Statement}

The results in this paper, and initial proofs of them, were found by ChatGPT (GPT-6 Astra) over many long conversations in which the authors chose the problems and directed the work. Claude (Opus 5.5) was then used to simplify several proofs and to help draft and reorganize parts of the exposition. The authors verified every proof and rewrote the final version of the paper. The authors used both models (GPT-6 Astra and Opus 5.5) for final copyediting. The authors take full responsibility for the correctness of all results and proofs in this paper.

\section{Introduction}\label{sec:intro}

Suppose that $n$ labeled points lie at unknown positions on the real line. We may choose any two labels and query the distance between the corresponding points. How many such queries suffice to reconstruct the placement up to translation and reflection? Damaschke~\cite{damaschke} introduced this problem with an application to DNA mapping as motivation. There, one seeks to recover the relative positions of markers along a chromosome from estimates of the distances between selected pairs. In the point placement problem, each query returns an exact distance. A nonadaptive algorithm chooses all pairs in advance, so all measurements can be made in parallel. An adaptive algorithm may use the distances it has already learned to decide which pair to measure next. 

The complexity of the problem depends on whether the points occupy distinct positions. If points may coincide, Damaschke~\cite{damaschke} showed that a nonadaptive algorithm must query all $\binom{n}{2}$ pairs. If the points are distinct, there is a simple nonadaptive algorithm using only $2n-3$ queries. Choose two points $a$ and $b$, query their distance, and query the distance from every other point to each of them. Once $a$ and $b$ are placed, the two distances to $a$ and $b$ uniquely determine the position of each remaining point. How much further can one reduce the number of queries?

Point placement on the line has been studied with noisy distance measurements~\cite{redstone2000algorithms} and, in the exact-distance model, with nonadaptive queries~\cite{damaschke}, with a bounded number of adaptive rounds~\cite{CLSY07, alam2009generalized, alam-mukhopadhyay14, alam2015three}, and with randomized queries~\cite{damaschke2006randomized}. We~\cite{MMM26} recently studied how many bits are needed to describe two noncongruent placements that give the same answers to a proposed set of distance queries, in other words, the size of a witness for a non-valid algorithm. In this paper we study deterministic algorithms, first when all queries must be chosen in advance and then when each query may depend on all previous answers.

Damaschke~\cite[Problem~3]{damaschke} asked whether a randomized algorithm could reconstruct the placement with high probability using $n+o(n)$ queries. He subsequently answered this question in the affirmative~\cite{damaschke2006randomized}. For deterministic algorithms, he posed the following questions.

\begin{tcolorbox}[title={\cite[Problem 12]{damaschke}}]
\phantomsection\label{box:pp}
\begin{quote}
    \emph{Prove nontrivial lower bounds for adaptive queries. Does there exist a strategy with less than $3n/2$ queries? (We do not know this even if adaptive queries are permitted.) Close the gaps between upper and lower bounds in both the nonadaptive and adaptive case. Is the best adaptive strategy more efficient than the best nonadaptive one?}
\end{quote}
\end{tcolorbox}

Our work resolves nearly all of these questions.
Damaschke's questions have motivated work on point placement on the line and several of its variants~\cite{damaschke2006randomized,CLSY07,alam2009generalized,AM10,alam-mukhopadhyay14,alam2015three,mukhopadhyay2016linear,kannan2016point,rahman2017distance,kannan2019study,gkasieniec2025anonymous}. Chin, Leung, Sung, and Yiu~\cite{CLSY07} answered one of these questions by giving a three-round algorithm using $5n/4+O(\sqrt{n})$ queries, below Damaschke's nonadaptive lower bound of $4n/3-O(1)$.

We resolve the nonadaptive problem completely. For over two decades, Damaschke's lower and upper bounds of $4n/3-O(1)$ and $8n/5+O(1)$ remained the best known. We improve both bounds and show that \emph{exactly} $\lceil 3(n-1)/2\rceil$ queries are necessary and sufficient for every $n\geq 3$ (\Cref{thm:main}). The same bound holds even if the goal is only to identify the two extreme labels (\Cref{thm:endpoint}).

For fully adaptive algorithms, we prove the first lower bound ruling out $n+o(n)$ deterministic queries with an unrestricted number of rounds. We show that every deterministic algorithm requires at least $\lceil(9n-4)/8\rceil$ queries in the worst case (\Cref{thm:lbmain}). Randomization therefore saves a linear number of queries even with full adaptivity, since Damaschke's randomized algorithm uses $n+o(n)$ queries and works correctly with high probability~\cite{damaschke2006randomized}. We also improve the adaptive upper bound from $5n/4+O(\sqrt{n})$ to $11n/9+O(1)$ (\Cref{thm:ubmain}). Determining the optimal leading constant in the adaptive case is the main open question that remains from our work.

The following table shows how our results compare to prior works.

\begin{table}[htbp]
\centering
\renewcommand{\arraystretch}{1.5}
\setlength{\tabcolsep}{4pt}
\newcommand{\boundcolwidth}{\dimexpr(\linewidth-8\tabcolsep-5\arrayrulewidth)/4\relax}
\begin{tabular}{|*{4}{>{\centering\arraybackslash}m{\boundcolwidth}|}}
\hline
\textbf{Setting} & \textbf{Previous best upper bound} & \textbf{Previous best lower bound} & \textbf{Our results} \\
\hline
Non-adaptive & $8n/5$~\cite{damaschke} & $4n/3$~\cite{damaschke} & $\lceil 3(n-1)/2\rceil$ (exact)\par \Cref{thm:main} \\
\hline
Adaptive, 2 rounds & $9n/7$~\cite{alam2015three} & $9n/8$~\cite{alam2015three} & \textemdash \\
\hline
Fully adaptive & $5n/4$ \cite{CLSY07} & $n$ (elementary) & $\leq 11n/9 + O(1)$\tablefootnote{Our upper bound can actually be witnessed by a four-round algorithm, see \Cref{app:four-round-upper} for details.}\par $\geq \lceil(9n-4)/8\rceil$\par \Cref{thm:ubmain}, \ref{thm:lbmain} \\
\hline
\end{tabular}
\caption{Deterministic query bounds for placing $n\geq 3$ distinct points on the line. Previous bounds are reported up to lower-order additive terms. The $5n/4$ upper bound was obtained in three rounds and therefore also applies with unrestricted adaptivity. The elementary lower bound of $n$ in the adaptive case follows because, in the worst case, each point needs at least two distance measurements to determine which side of a measured neighbor it lies on.}
\label{table:bounds}
\end{table}

\subsection{Nonadaptive Results}
Following Damaschke~\cite{damaschke}, we represent a nonadaptive query algorithm (which we also refer to as a query set) by a graph whose vertices are the labels and whose edges are the queried pairs. The queries suffice to reconstruct every placement of distinct points on the line precisely when the graph is \emph{line rigid}, meaning that its edge lengths determine every such placement up to translation and reflection. Thus the deterministic nonadaptive query complexity $\qna(n)$ is the minimum number of edges in a line-rigid graph on $n$ vertices.
\begin{theorem}\label{thm:main}
For every integer $n\geq3$, the deterministic nonadaptive query complexity of point placement on the line is
\[
 \qna(n)=\ceil{\frac{3(n-1)}2}
 =\begin{cases}
 \frac{3n-3}{2},&n\text{ odd},\\
 \frac{3n-2}{2},&n\text{ even}.
 \end{cases}
\]
\end{theorem}

The proofs of our nonadaptive bounds are surprisingly simple. Our main contribution here is to connect results on line rigidity, Cartesian products, and matching cuts, each of which were originally studied in different contexts.

To establish his lower bound of $4/3$ on the asymptotic density of line-rigid graphs, Damaschke~\cite{damaschke} derived several necessary structural properties of such graphs and combines them with graph reductions and a counting argument. In contrast, our approach exploits Garamv\"olgyi's characterization of line rigidity in terms of $S$-primality~\cite{garamvolgyi22}. A \emph{matching cut} is a partition of the vertices into two nonempty sets such that the edges between the two sets form a matching. Garamv\"olgyi's characterization, together with a result of Klav\v{z}ar, Lipovec, and Petkov\v{s}ek~\cite{klp00} (who attribute it to Lamprey and Barnes~\cite{lb81}), implies that a line-rigid graph on at least three vertices has no matching cut. Bonsma, Farley, and Proskurowski~\cite{bfp10} showed that every $n$-vertex graph with no matching cut has at least $\lceil 3(n-1)/2\rceil$ edges, yielding our lower bound.

For his upper bound, Damaschke~\cite{damaschke} constructs an infinite family of line-rigid graphs by repeatedly gluing copies of a fixed line-rigid graph along an edge. Using Damaschke's seven-vertex jewel graph as a building block yields an asymptotic density of $8/5$. In contrast, we directly use the family of graphs $A_k$ studied by Klav\v{z}ar, Lipovec, and Petkov\v{s}ek~\cite{klp00}, of which Damaschke's jewel is precisely the member $A_4$. Each $A_k$ has $2k-1$ vertices and $3k-3$ edges, and its line rigidity follows from its $S$-primality and Garamv\"olgyi's characterization. This gives a construction matching the lower bound for every odd $n\geq 5$ without the need to glue smaller line-rigid graphs, while a triangle handles $n=3$. For even $n$, we take the construction on $n-1$ vertices and join a new vertex to two distinct old vertices. The distances to these two vertices uniquely determine the position of the new vertex, and the resulting graph has exactly $\lceil 3(n-1)/2\rceil$ edges, completing the upper bound proof.

A natural follow-up question is the following: could one use fewer queries if we only wanted to identify the two extreme labels rather than reconstruct the whole point placement? Perhaps surprisingly, we answer this in the negative. We show that every nonadaptive query set that identifies the unordered pair of extreme labels for every placement also determines the entire placement. Thus even this task requires $\lceil 3(n-1)/2\rceil$ nonadaptive queries.

\begin{theorem}\label{thm:endpoint}
For every $n\geq 3$, exactly $\lceil 3(n-1)/2\rceil$ deterministic nonadaptive distance queries are necessary and sufficient to identify the unordered pair of extreme labels in an injective placement of $n$ labeled points on the line.
\end{theorem}
The upper bound is immediate from the upper bound in \Cref{thm:main}.
For the lower bound, suppose we query fewer than $\lceil 3(n-1)/2\rceil$ distances. By \Cref{thm:main}, these queries cannot reconstruct every placement, so their query graph is not line rigid. We show that for every such graph there are two injective placements with the same queried distances but different pairs of extreme labels. The algorithm receives the same answers on both placements and must therefore give the wrong pair on one of them.

\subsection{Adaptive Results}

We describe our adaptive results at a high level in this section. 

How close can a deterministic algorithm come to the $n+o(n)$ queries achieved by Damaschke's randomized algorithm~\cite{damaschke2006randomized}? We show that even with an unrestricted number of rounds, every deterministic algorithm requires a linear number of additional queries.

\begin{theorem}\label{thm:lbmain}
For every $n\geq 3$, any deterministic adaptive algorithm that reconstructs every injective placement of $n$ labeled points on the line requires at least $\lceil(9n-4)/8\rceil$ distance queries in the worst case.
\end{theorem}

A lower bound of $n$ is easy to show since, in a generic placement, any point involved in only one query can be reflected across its queried neighbor without changing any answer. Thus every point must be involved in at least two queries, and each query involves only two points. To see where the additional queries come from, consider the queries that join two previously disconnected components of the query graph. The same argument as above shows that every correct algorithm must make $n-1$ such queries, since otherwise one component could be translated without changing any answer. These queries form a spanning tree. We design an adversary who chooses their answers as the tree grows, assigning length one to the edges of a greedily chosen matching and successively larger lengths to the remaining tree edges. This choice leaves ambiguities in how parts of the tree are oriented on the line. We show that resolving all of them requires at least $\lceil(n+4)/8\rceil$ queries beyond the $n-1$ tree edges.

For the upper bound, we build on the path-closing technique of Chin, Leung, Sung, and Yiu~\cite{CLSY07}. They gave a three-round algorithm using $5n/4+O(\sqrt{n})$ queries. In the first round they query the edges of a tree together with a collection of disjoint pairs. In the second round they join these pairs to the tree to form short paths. The lengths learned so far allow them to choose a final query for each path that closes it into a six-cycle whose measured edge lengths determine the relative positions of its vertices. In this way, a single closing query helps locate several points at once.

We improve this query bound with unrestricted adaptivity.

\begin{theorem}\label{thm:ubmain}
There is a deterministic adaptive algorithm that reconstructs any injective placement of $n$ labeled points on the line using at most $11n/9+O(1)$ distance queries.
\end{theorem}

Our algorithm uses the same idea of choosing how to close a path based on the lengths of its edges. With unrestricted adaptivity, we can do this repeatedly while maintaining the same structure from one iteration to the next. The first phase of our algorithm is to spend $O(1)$ queries to locate a root $r$ and a constant number of other points, which we call \emph{anchors}. We also prepare a collection of points whose distances to their respective anchors are known, together with a separate pair of points at a known distance from each other.

Each iteration then begins by querying the three edges of a star on four fresh points. Using the measured lengths, we join the star to a path starting at $r$ and choose a closing query that determines the positions of several points on the path. If some leaves of the star are still unlocated, we use the prepared pair to form and close one more path. We then replace the points used from our collections, so that the next iteration starts with the same structure. Including these replacements, an iteration uses seven queries for six new points if the first closing suffices, and eleven queries for nine new points otherwise. Thus we use at most $11/9$ queries per new point, with only $O(1)$ queries needed for initialization and a brute-force cleanup at the end when there are not enough vertices available to restore the needed structure to begin another iteration. The adaptive upper bound is our most technical contribution in this paper.

Appendix~\ref{app:four-round-upper} shows that four adaptive rounds
suffice for the same $11n/9+O(1)$ bound.

\section{Preliminaries}\label{sec:prelims}

Write $[n]=\{1,\ldots,n\}$. Unless stated otherwise, graphs are finite, simple, and nonempty. For a graph $G=(V,E)$, write $N_G(v)$ for the neighborhood of $v$ and $d_G(v)$ for its degree, omitting the subscript when clear. Write $K_A$ for the complete graph on vertex set $A$.

\subsection{Line realizations and point placement}

In this section we formally define the setup for the point placement problem on the line.

\begin{definition}[Line realizations and line rigidity]\label{def:realizations}\label{def:rigidity}
A \emph{line realization} of a graph $G=(V,E)$ is a map $p:V\to\mathbb R$. Two realizations $p,q$ are \emph{equivalent} if $|p(u)-p(v)|=|q(u)-q(v)|$ for every $uv\in E$, and \emph{congruent} if $q(v)=\varepsilon p(v)+c$ for every $v\in V$, for some $\varepsilon\in\{-1,1\}$ and $c\in\mathbb R$. The graph is \emph{line rigid} if every two equivalent injective realizations are congruent.
\end{definition}

\begin{definition}[Point placement problem on the line]\label{def:point-placement}
An input to the \emph{point placement problem on the line} is an injective map $p:[n]\to\mathbb R$. A query specifies $\{u,v\}\in\binom{[n]}2$ and returns $|p(u)-p(v)|$. The task is to output a map congruent to $p$.
\end{definition}

\begin{definition}[Adaptive and nonadaptive algorithms]\label{def:algorithm-models}
For the point placement problem of Definition~\ref{def:point-placement}, a \emph{nonadaptive} algorithm chooses all queried pairs before receiving any answers. An \emph{adaptive} algorithm may choose each pair based on the answers to earlier queries and may use any number of rounds. In both models, all computations that do not involve queries are unrestricted.

Let $\qna(n)$ and $\qad(n)$ denote the least $q$ such that a deterministic algorithm in the respective model correctly reconstructs every placement of $n$ points up to congruence using at most $q$ queries.
\end{definition}

\section{Tight Nonadaptive Bounds}\label{sec:model}

We begin by introducing relevant prerequisites for our nonadaptive results.

Recall that we work in Damaschke's model~\cite{damaschke}, where each query returns an exact distance and the cost is the number of queries. Following Damaschke, we identify a nonadaptive query set $E$ with the graph $G=([n],E)$, which we call the \emph{query graph}. The answers determine every placement of the $n$ distinct points up to translation and reflection exactly when $G$ is line rigid (also see~\cite[Section~1.1]{alam-mukhopadhyay14}).

\begin{proposition}\label{prop:query-graph}
For every $n\geq1$, $\qna(n)$ is the minimum number of edges in a line-rigid graph on $n$ vertices.
\end{proposition}

For completeness, Appendix~\ref{app:nonadaptive-proofs} provides self-contained proofs of the previously known results used in this section.

\subsection{Matching cuts}

\begin{definition}[Matching cuts and matching immunity]\label{def:matching-cuts}
For a graph $G=(V,E)$ and a nonempty proper subset $A\subset V$, let
\[
 \delta_G(A)=\{uv\in E:u\in A,\ v\in V\setminus A\}.
\]
The cut $\delta_G(A)$ is a \emph{matching cut} if its edges have pairwise disjoint endpoints (an empty cut is a valid matching cut). A graph is \emph{matching immune} if it has no matching cut.
\end{definition}

Equivalently, a matching cut is a coloring of the vertices of $G$ with two colors (both of which are used), such that each vertex is incident with at most one edge joining different colors. We call this a \emph{matching-cut coloring} and an edge joining different colors a \emph{crossing edge}.

\subsection{Cartesian products and grid realizations}

\begin{definition}[Cartesian product]\label{def:cartesian-product}
For graphs $H, K$, the \emph{Cartesian product} $H\square K$ has vertex set $V(H)\times V(K)$. Distinct vertices $(h,k)$ and $(h',k')$ are adjacent if and only if either $h=h'$ and $kk'\in E(K)$, or $k=k'$ and $hh'\in E(H)$. A subgraph of the product is \emph{nontrivial} if neither coordinate projection is constant on its vertices.
\end{definition}

\begin{definition}[$S$-primality]\label{def:s-prime}
A graph is \emph{$S$-composite} if it is isomorphic to a nontrivial subgraph of some Cartesian product, and \emph{$S$-prime} otherwise. The subgraph need not be induced.
\end{definition}

For connected graphs, Garamv\"olgyi~\cite[Corollary~3.1]{garamvolgyi22} characterized the graphs that admit an injective realization with a noncongruent equivalent realization. The second realization in his formulation need not be injective. The proof in \Cref{app:nonadaptive-proofs} observes that every $S$-composite graph admits two equivalent, noncongruent realizations that are \emph{both} injective, as required by our definition of line rigidity.

\begin{theorem}[Rigidity characterization~{\cite[Corollary~3.1]{garamvolgyi22}}]\label{thm:grid-rigid}
A finite simple graph with at least one vertex is line rigid if and only if it is $S$-prime.
\end{theorem}

An $n$-vertex graph embedded in a Cartesian product uses at most $n$ values in each coordinate. In particular this shows that every $n$-vertex $S$-composite graph is isomorphic to a nontrivial subgraph of $K_n\square K_n$.
We use the following coordinate description of these embeddings. Two distinct points of $\mathbb R^2$ are \emph{grid-adjacent} if they share a coordinate.

\begin{definition}[Grid realization]\label{def:grid}
An \emph{injective grid realization} of $G=(V,E)$ is an injective map $\varphi:V\to\mathbb R^2$ sending adjacent vertices to grid-adjacent points. It is \emph{nontrivial} if both coordinate functions are nonconstant, and \emph{trivial} otherwise. An edge is \emph{horizontal} if its endpoints share their second coordinate and \emph{vertical} if they share their first coordinate.
\end{definition}
The following observation is immediate from the above definition.

\begin{observation}\label{lem:trivial-grid}
For a connected graph, an injective grid realization is trivial if and only if all its edges are horizontal or all its edges are vertical.
\end{observation}

The following observation is also easy to see.
\begin{observation}[Common grid-neighbors]\label{lem:common-neighbors}
Let $P,Q\in\mathbb R^2$ be distinct, and let $Z$ be grid-adjacent to both.
\begin{enumerate}
\item If $P,Q$ lie on the same horizontal line, then $Z$ lies on that line. The analogous statement holds for a vertical line.
\item If $P=(p_1,p_2)$ and $Q=(q_1,q_2)$ differ in both coordinates, then $Z\in\{(p_1,q_2),(q_1,p_2)\}$.
\end{enumerate}
\end{observation}
Garamv\"olgyi showed the following (see the paragraph preceding Corollary~3.1 in~\cite{garamvolgyi22}). 

\begin{lemma}[\cite{garamvolgyi22}]\label{lem:product-grid}
A graph is $S$-composite if and only if it has an injective nontrivial grid realization.
\end{lemma}

\subsection{The Nonadaptive Lower Bound}\label{sec:lower}

To see why a matching cut obstructs line rigidity, consider its crossing edges. Since they have disjoint endpoints, we can choose an injective placement in which each endpoint on the second side lies one unit to the right of its partner on the first side. Translating the second side two units to the left reverses every crossing edge while preserving all edge lengths. For graphs with at least three vertices, the placement can be chosen so that the translated placement is also injective and is not congruent to the original.

Klav\v{z}ar, Lipovec, and Petkov\v{s}ek~\cite[Corollary~2]{klp00}, attributing the result to Lamprey and Barnes~\cite{lb81}, show that a connected graph on at least three vertices with a matching cut is $S$-composite. By contraposition, every connected $S$-prime graph on at least three vertices is matching immune. Combining this with Theorem~\ref{thm:grid-rigid}, and observing that disconnected graphs on at least three vertices are not line rigid, gives the following lemma.

\begin{lemma}[Matching-cut obstruction~\cite{klp00,lb81}]\label{lem:rigid-immune}
Every line-rigid graph with at least three vertices is matching immune.
\end{lemma}

\begin{remark}
The restriction to at least three vertices is necessary: $K_2$ is line rigid, but its single edge is a matching cut.
\end{remark}

The following extremal bound is due to Bonsma, Farley, and Proskurowski~\cite[Theorem~2.1]{bfp10}.

\begin{theorem}[Matching-immune edge bound~{\cite[Theorem~2.1]{bfp10}}]\label{thm:immune-bound}
Every matching-immune simple graph on $n\geq1$ vertices has at least $\ceil{3(n-1)/2}$ edges.
\end{theorem}

\begin{corollary}\label{cor:lower}
For every $n\geq3$, $\qna(n)\geq\ceil{3(n-1)/2}$.
\end{corollary}
\begin{proof}
By Proposition~\ref{prop:query-graph}, the query graph must be line rigid, with the number of edges in the query graph equalling the number of queries made. Lemma~\ref{lem:rigid-immune} implies that it must be matching immune, and Theorem~\ref{thm:immune-bound} gives the edge lower bound.
\end{proof}

\subsection{The Nonadaptive Upper Bound}\label{sec:upper}
For $n\geq3$, we construct line-rigid graphs that attain the lower bound in \Cref{cor:lower}. By \Cref{prop:query-graph}, it suffices to exhibit an $n$-vertex line-rigid graph with $\ceil{3(n-1)/2}$ edges.

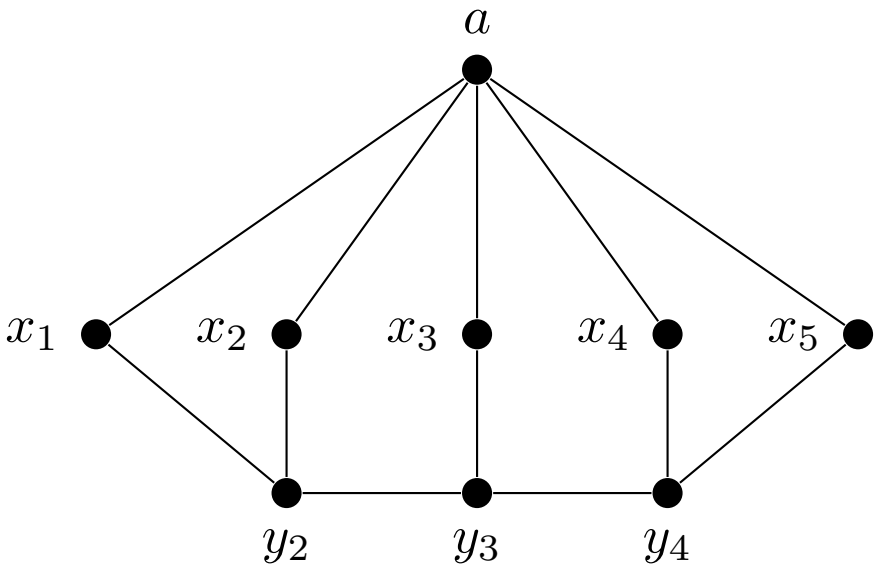
\begin{figure}[htbp]
\centering
\begin{tikzpicture}[x=1.8cm,y=1.25cm,scale=.7,
 vertex/.style={circle,fill=black,inner sep=2pt},
 every node/.style={font=\small}]
\node[vertex,label=above:{$a$}] (a) at (2,2) {};
\foreach \i in {1,...,5}{
 \node[vertex,label=left:{$x_{\i}$}] (x\i) at ({\i-1},0) {};
 \draw (a)--(x\i);
}
\foreach \i in {2,...,4}{
 \node[vertex,label=below:{$y_{\i}$}] (y\i) at ({\i-1},-1.2) {};
 \draw (x\i)--(y\i);
}
\draw (x1)--(y2)--(y3)--(y4)--(x5);
\end{tikzpicture}
\caption{The graph $A_5$, with nine vertices and twelve edges.}
\label{fig:Ak}
\end{figure}

For an integer $k\geq3$, let $A_k$ be the graph of Klav\v{z}ar, Lipovec, and Petkov\v{s}ek~\cite{klp00}, defined by
\begin{align*}
 V(A_k)&=\{a,x_1,\ldots,x_k,y_2,\ldots,y_{k-1}\},\\
 E(A_k)&=\{ax_i:1\leq i\leq k\}
 \cup\{x_i y_i:2\leq i\leq k-1\}\cup\{y_i y_{i+1}:2\leq i\leq k-2\}
 \cup\{x_1y_2,x_ky_{k-1}\}.
\end{align*}
The graph is connected and has $2k-1$ vertices and $k+(k-2)+(k-3)+2=3k-3$ edges. In particular, $A_3=K_{2,3}$. See Figure~\ref{fig:Ak} for a pictorial representation of $A_5$. Damaschke's jewel graph~\cite{damaschke} can be easily seen to be isomorphic to $A_4$.

Klav\v{z}ar, Lipovec, and Petkov\v{s}ek proved the stronger statement that $A_k$ is basic $S$-prime~\cite[Theorem~6]{klp00}. We use the following consequence.

\begin{theorem}[{\cite[Theorem~6]{klp00}}]\label{thm:Ak}
For every $k\geq3$, the graph $A_k$ is $S$-prime.
\end{theorem}

The following observation extends a line-rigid graph by one vertex.

\begin{lemma}\label{lem:two-anchors}
Let $G$ be a line-rigid graph with at least two vertices. Add one new vertex $z$ joined to any two distinct vertices $u,v$ of $G$. The resulting graph is line rigid.
\end{lemma}
\begin{proof}
Take two equivalent injective realizations of the enlarged graph. Their restrictions to $G$ are congruent, so apply a congruence to one realization to make these restrictions coincide. Write $a,b$ for the common coordinates of $u,v$, with $a\ne b$, and $t,s$ for the respective coordinates of $z$. Equality of the two queried distances gives $(t-a)^2=(s-a)^2$ and $(t-b)^2=(s-b)^2$. Subtracting yields $2(b-a)(t-s)=0$, so $t=s$. The aligned realizations therefore coincide everywhere.
\end{proof}

\begin{proof}[Proof of Theorem~\ref{thm:main}]
For $n\geq3$, Corollary~\ref{cor:lower} gives the lower bound. For odd $n\geq5$, set $k=(n+1)/2$ and query the edges of $A_k$. Theorems~\ref{thm:Ak} and~\ref{thm:grid-rigid} imply that $A_k$ is line-rigid.  Proposition~\ref{prop:query-graph} then implies that this is a query graph corresponding to a valid nonadaptive query algorithm, of cost exactly the number of edges in the graph, which is $3k-3=3(n-1)/2$. For $n=3$, use $K_3$, which is line rigid by applying Lemma~\ref{lem:two-anchors} to $K_2$. This concludes the proof for odd $n \geq 3$.

For even $n\geq4$, take the construction on $n-1$ vertices and add a new vertex joined to two distinct old vertices. By Lemma~\ref{lem:two-anchors} it remains line rigid. Its number of edges is
\[
 \frac{3(n-2)}2+2=\frac{3n-2}2=\ceil{\frac{3(n-1)}2}.
\]
\Cref{prop:query-graph} then yields the desired upper bound.
\end{proof}

\subsection{Endpoint rigidity}\label{sec:endpoint-rigidity}

In this section we show that the tight nonadaptive bounds from the previous subsection also hold for the seemingly simpler task of identifying the two extreme points of a realization rather than reconstruct the realization entirely.

We first define the notion of endpoint rigidity. Recall \Cref{def:rigidity}. 
\begin{definition}[Endpoint rigidity]\label{def:endpoint-rigidity}
For an injective line realization $p$ of a graph $G=(V,E)$ with at least two vertices, let
\[
 \operatorname{End}(p)=
 \left\{\operatorname*{arg\,min}_{v\in V}p(v),
        \operatorname*{arg\,max}_{v\in V}p(v)\right\}.
\]
The graph $G$ is \emph{endpoint rigid} if $\operatorname{End}(p)=\operatorname{End}(q)$ for every two equivalent injective line realizations $p,q$.
\end{definition}

The following is our main theorem in this subsection.

\begin{theorem}\label{thm:endpoint-rigidity}
A finite simple graph on at least three vertices is endpoint rigid if and only if it is line rigid.
\end{theorem}
\begin{proof}
If $G$ is line rigid, then any two equivalent injective realizations are congruent and hence have the same unordered pair of extreme labels. For the converse, suppose that $G$ is not line rigid. We construct two equivalent injective realizations with different pairs of extreme labels.

Suppose first that $G$ is connected. Since $G$ is not line rigid, it is $S$-composite by \Cref{thm:grid-rigid}. By \Cref{lem:product-grid}, $G$ therefore admits an injective grid realization $\varphi(v)=(x_v,y_v)$ in which both coordinate functions are nonconstant. In this realization, there exists a column containing at least two vertices. Indeed, since the $y$-coordinate is nonconstant and $G$ is connected, some edge has endpoints with different $y$-coordinates. Its endpoints must lie in the same column. Number the columns $1,\ldots,k$, with this column last, and write $c(v)$ for the column number of $v$. Since the $x$-coordinate is also nonconstant, $k\geq 2$. Choose an injective map $B$ from the set of $y$-coordinates into $(0,1/2)$ and define
\[
p(v)=c(v)+B(y_v),\qquad q(v)=c(v)-B(y_v).
\]
In both realizations, column $i$ lies in $(i-1/2,i+1/2)$. These intervals are disjoint, and vertices within a column have distinct $B$-values, so both realizations are injective. For a horizontal edge $uv$, the endpoints have the same $y$-coordinate, so its length in both realizations is $|c(u)-c(v)|$. For a vertical edge $uv$, the endpoints lie in the same column, so its length in both is $|B(y_u)-B(y_v)|$. Thus $p$ and $q$ are equivalent.

In $p$, the rightmost label is the vertex of column $k$ with the largest $B$-value. In $q$, it is the vertex of that column with the smallest $B$-value. These labels differ because column $k$ contains at least two vertices. Both leftmost labels belong to column $1$, so the unordered pairs of extreme labels differ as well.

Finally, if $G$ is disconnected, choose a component $C$ with at least two vertices outside it, which is possible since $|V|\geq 3$. Translating $C$ first to the right of all vertices outside $C$ and then to their left preserves every edge length, but changes the extreme label outside $C$ from the leftmost vertex of $V\setminus C$ to its rightmost vertex. Thus $G$ is not endpoint rigid in this case either.
\end{proof}

By \Cref{thm:endpoint-rigidity}, the query graph of any nonadaptive algorithm that identifies the extreme points in a realization must be line rigid. Proposition~\ref{prop:query-graph} and Theorem~\ref{thm:main} show that the minimum number of deterministic nonadaptive queries needed to identify the unordered pair of extreme labels is also $\ceil{3(n-1)/2}$. The upper bound follows easily from the upper bound in \Cref{thm:main} since reconstructing a realization also identifies the extreme points. This proves \Cref{thm:endpoint}.

\section{Adaptive results}\label{sec:adaptive-results}
We first prove the lower bound in \Cref{thm:lbmain} and then the upper bound in \Cref{thm:ubmain}.

\subsection{The Fully Adaptive Lower Bound}\label{sec:adaptive-lower}

Recall that we consider adaptive algorithms in the model of \Cref{def:algorithm-models}.

\begin{theorem}\label{thm:adaptive-lower}
For every integer $n\geq 3$,
\[
 \qad(n)\geq n-1+\ceil{\frac{n+4}{8}}
             =\ceil{\frac{9n-4}{8}}.
\]
\end{theorem}

Fix a correct deterministic algorithm. We construct an adversary witnessing the desired lower bound. The adversary starts with an edgeless graph $F$ on $[n]$ and an empty matching $M$. Whenever the algorithm queries a pair $uv$ in different components of $F$, we call this a \emph{forest query} and add $uv$ to $F$. If both endpoints are unmatched, the adversary also adds $uv$ to $M$ and answers $1$. For forest queries with at least one matched endpoint, it answers with the successive lengths $L_j=n2^j$, starting at $j=0$. Thus $F$ remains a forest and $M$ is a maximal matching in $F$ at every stage.

A query $uv$ within a component of $F$ is an \emph{extra query}. The adversary answers it with $|p(u)-p(v)|$, where $p$ is the placement maintained as described in \Cref{sec:adaptive-regions}.

At termination $F$ must be a spanning tree, since otherwise one component could be translated without changing any answer.

\begin{figure}[H]
\centering
\begin{tikzpicture}[x=1cm,y=1cm,font=\small]
\foreach \step/\xx/\yy/\heading in {
1/0/0/{(a) Query \(ab\)},
2/4.65/0/{(b) Query \(cd\)},
3/9.3/0/{(c) Query \(bc\)},
4/0/-3.5/{(d) Query \(ce\)},
5/4.65/-3.5/{(e) Query \(ef\)},
6/9.3/-3.5/{(f) Query \(cg\)}}{
 \begin{scope}[shift={(\xx,\yy)}]
 \path[use as bounding box] (-.4,-1.4) rectangle (3.65,1.7);
 \node[font=\bfseries] at (1.45,1.5) {\heading};
 \coordinate (a) at (0,-.55); \coordinate (b) at (0,.55);
 \coordinate (c) at (1.45,.55); \coordinate (d) at (1.45,-.55);
 \coordinate (e) at (2.9,.55); \coordinate (f) at (2.9,-.55);
 \coordinate (g) at (1.45,-1.2);
 \draw[advmatched] (a)--node[left] {\(1\)}(b);
 \ifnum\step>1 \draw[advmatched] (c)--node[right] {\(1\)}(d); \fi
 \ifnum\step>2 \draw[advforest] (b)--node[above] {\(7\)}(c); \fi
 \ifnum\step>3 \draw[advforest] (c)--node[above] {\(14\)}(e); \fi
 \ifnum\step>4 \draw[advmatched] (e)--node[right] {\(1\)}(f); \fi
 \ifnum\step>5 \draw[advforest] (c) to[bend right=48] node[left,xshift=-2pt] {\(28\)}(g); \fi
 \foreach \v in {a,b,c,d,e,f,g}{
   \node[advvertex,label={above left:\(\v\)}] at (\v) {};
 }
 \end{scope}
}
\draw[advmatched] (-.2,-5.45)--(.55,-5.45);
\node[anchor=west] at (.7,-5.45) {\(M\): both endpoints unmatched when queried};
\draw[advforest] (7.8,-5.45)--(8.55,-5.45);
\node[anchor=west] at (8.7,-5.45) {\(F\setminus M\): length \(L_j\)};
\end{tikzpicture}
\caption{The evolution of $F$ and $M$ over six forest queries on $n=7$ labels. Intervening extra queries are omitted since they leave both $F$ and $M$ unchanged. Every displayed edge belongs to \(F\). Edges \(ab,cd,ef\) enter \(M\) and receive length \(1\). Edges \(bc,ce,cg\) stay outside \(M\) and receive \(L_0=7,L_1=14,L_2=28\), respectively.}
\label{fig:adaptive-length-history}
\end{figure}
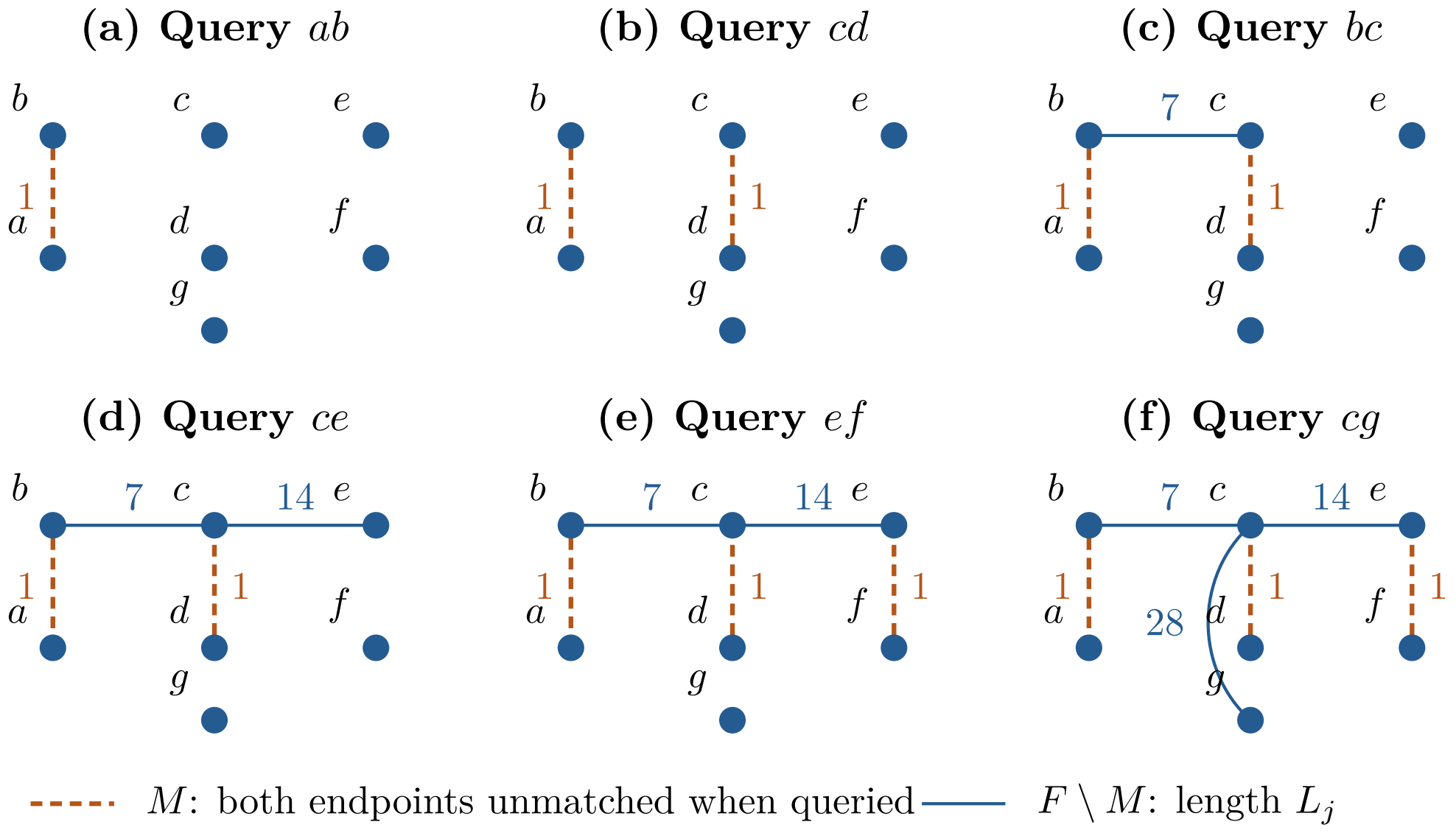

Figure~\ref{fig:adaptive-length-history} illustrates how the adversary assigns lengths to forest queries; Figure~\ref{fig:adaptive-regions} shows the components that remain after removing the matching edges.

For a tree with assigned positive lengths, a \emph{signed realization} is obtained by setting one vertex coordinate and choosing a sign for the displacement from parent to child on each edge of the rooted tree. Each other coordinate is the root coordinate plus the signed sum along its unique path from the root. Conversely, any placement with the assigned tree lengths arises this way, since each parent-to-child displacement must be one of the two signed values of its length.

\begin{lemma}\label{lem:adaptive-injectivity}
Every signed realization of every component of $F$ with the prescribed lengths is injective.
\end{lemma}
\begin{proof}
The coordinate difference between two distinct vertices in the same component is the signed sum of the edge lengths on the path between them. If all edges on the path belong to $M$, then it consists of a single unit edge. Otherwise, the edges outside $M$ contribute a nonzero multiple of $n$, since the largest power of two exceeds the sum of all smaller powers of two. The unit edges contribute at most $n-1$ in absolute value, so the total cannot vanish.
\end{proof}

\subsubsection{Regions and the orientation invariant}\label{sec:adaptive-regions}

The adversary maintains a placement of each component of $F$ consistent with all answers so far. Write $x_v$ for the current coordinate of $v$ within its component.

\begin{figure}[H]
\centering
\begin{tikzpicture}[x=1cm,y=1cm,font=\small]
 \path[advregion] (-.55,.35) rectangle (6.55,1.6);
 \path[advregion] (-.55,-1.0) rectangle (.55,-.25);
 \path[advregion] (2.45,-1.0) rectangle (3.55,-.25);
 \path[advregion] (5.45,-1.0) rectangle (6.55,-.25);
 \coordinate (b) at (0,.8); \coordinate (c) at (3,.8);
 \coordinate (e) at (6,.8); \coordinate (g) at (4.5,.8);
 \coordinate (a) at (0,-.6); \coordinate (d) at (3,-.6); \coordinate (f) at (6,-.6);
 \draw[advforest] (b)--node[above] {\(7\)}(c);
 \draw[advforest] (c) to[bend left=40] node[above] {\(14\)}(e);
 \draw[advforest] (c)--node[above] {\(28\)}(g);
 \draw[advmatched,-{Latex}] (a)--node[left] {\(+1\)}(b);
 \draw[advmatched,-{Latex}] (d)--node[left] {\(+1\)}(c);
 \draw[advmatched,-{Latex}] (f)--node[right] {\(+1\)}(e);
 \foreach \v in {a,b,c,d,e,f,g}{\node[advvertex,label={below right:\(\v\)}] at (\v) {};}
 \node[anchor=west,align=left] at (7.05,1.05) {\(S=\{b,c,e,g\}\), \(\tau(S)=+1\)\\
 \(x_b-x_a=x_c-x_d=x_e-x_f=1\)};
 \node[anchor=west,align=left] at (7.05,-.6) {\(\{a\},\{d\},\{f\}\)\\each has sign \(-1\)};
 \node[align=center] at (3,-1.6) {Deleting the three dashed matching edges\\leaves \(m+1=4\) regions.};
\end{tikzpicture}
\caption{Regions of the final tree in Figure~\ref{fig:adaptive-length-history}. One placement is $(x_a,x_b,x_c,x_d,x_e,x_f,x_g)=(-1,0,7,6,21,20,35)$. Moving every vertex of $S=\{b,c,e,g\}$ two units to the left gives a second placement $(-1,-2,5,6,19,20,33)$ with the same forest-edge lengths. Note that the two placements are not congruent (since, e.g., the distance between $a$ and $c$ is $8$ in the first and $6$ in the second).}
\label{fig:adaptive-regions}
\end{figure}
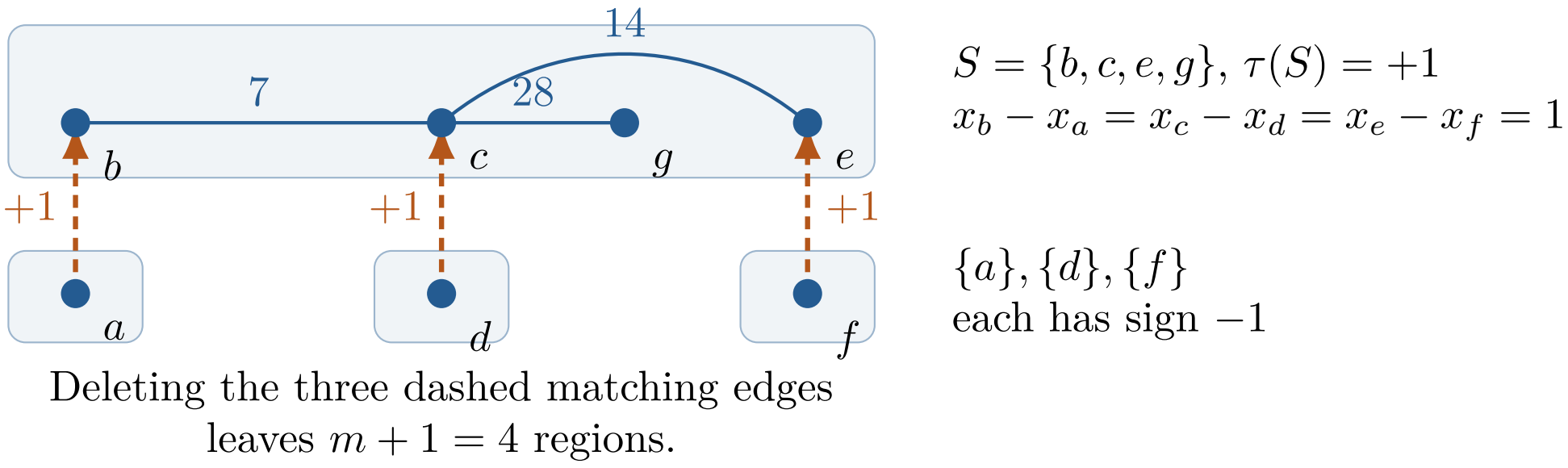

Call each component of $F-M$ a \emph{region}, and write $\bar u$ for the mate of a matched vertex $u$. Within each region, all matched vertices lie one unit to the same side of their respective mates. Formally, the adversary maintains a sign $\tau(S)\in\{-1,1\}$ for each region $S$ such that
\begin{equation}\label{eq:adaptive-orientation}
x_u-x_{\bar u}=\tau(S) \qquad \text{for every matched vertex $u\in S$.}
\end{equation}
Figure~\ref{fig:adaptive-regions} shows one placement of the final tree in Figure~\ref{fig:adaptive-length-history}. Deleting the matching edges $ab$, $cd$, and $ef$ leaves the region $S=\{b,c,e,g\}$ and the three singleton regions $\{a\}$, $\{d\}$, and $\{f\}$. In the placement shown, the adversary maintains $\tau(S)=+1$, so $b$, $c$, and $e$ each lie one unit to the right of their respective mates $a$, $d$, and $f$. Reading the same differences from the mates' side gives sign $-1$ for each singleton region.

The two placements in Figure~\ref{fig:adaptive-regions} agree on every forest query, but an extra query such as $ac$ distinguishes them. We specify an adversary strategy, and show that after each query, the adversary's answers so far are consistent with an injective placement satisfying \Cref{eq:adaptive-orientation}. We then use the regions to bound how many extra queries the algorithm must make before those answers determine the placement up to congruence.

\begin{tcolorbox}[title={The adversary}]
Initially, each vertex forms its own component, with coordinate zero and region sign $+1$. If $uv$ is an extra query, the adversary returns $|x_u-x_v|$ in the current placement and leaves the placement and all region signs unchanged.

Now consider a forest query $uv$. If both endpoints are unmatched, the adversary answers $1$ and adds $uv$ to $M$. Otherwise, it answers with the next prescribed length $L_j=n2^j$. In both cases, it adds $uv$ to $F$.

Let $C_u$ and $C_v$ be the components containing $u$ and $v$ before the query. Write $S_u$ for the region containing $u$ and $S_v$ for the region containing $v$. To place the joined component, the adversary keeps $C_u$ fixed and moves $C_v$ as follows. Whenever it reflects $C_v$, it also negates the sign of every region in $C_v$.

\begin{itemize}
\item If $uv$ enters $M$, the regions remain unchanged, since $uv$ is deleted when forming $F-M$. The vertices $u$ and $v$ are now mates, so their regions need opposite signs. The adversary reflects $C_v$ if necessary so that $\tau(S_v)=-\tau(S_u)$, then translates $C_v$ so that $x_u-x_v=\tau(S_u)$. Thus $u$ and $v$ are one unit apart, and $x_v-x_u=\tau(S_v)$ as required.
\item If $uv$ stays outside $M$, it joins $S_u$ and $S_v$ into a single region of $F-M$. The adversary reflects $C_v$ if necessary so that $\tau(S_v)=\tau(S_u)$, then translates $C_v$ so that $x_v-x_u=L_j$. It assigns the common sign to the merged region.
\end{itemize}
\end{tcolorbox}

\begin{lemma}\label{lem:adaptive-online}
After each query, the adversary's placement of each component of $F$ satisfies \Cref{eq:adaptive-orientation} and realizes every answer given within that component. Every finite transcript has an injective realization on the line.
\end{lemma}

\begin{proof}
Initially there are no answers to preserve and no matched vertices. An extra query is answered from the current placement, so the claim continues to hold. For a forest query, every earlier query involving a vertex of $C_v$ had both endpoints in $C_v$. Hence reflecting or translating $C_v$ preserves every earlier answer. A reflection negates both sides of \Cref{eq:adaptive-orientation} for every previously matched vertex in $C_v$, and a translation leaves both sides unchanged. If $uv$ enters $M$, the update enforces \Cref{eq:adaptive-orientation} at the two newly matched vertices. Otherwise, the two regions that merge already have the same sign after the reflection, if one was needed. In both cases the translation gives $uv$ its prescribed length.

Each component realizes its prescribed forest lengths, so its placement is injective by \Cref{lem:adaptive-injectivity}. Translating the components into disjoint intervals gives a single injective placement consistent with every answer so far.
\end{proof}

\subsubsection{Queries forced by ambiguity}\label{sec:adaptive-ambiguity}

Consider the transcript when the algorithm stops, and let $x$ be an injective placement realizing it, obtained from the adversary's component placements as in \Cref{lem:adaptive-online}. We will show that for each region $S$, the algorithm must have made an extra query with exactly one endpoint in $S$. Otherwise, we can move $S$ to obtain a second, noncongruent placement with the same answers.

At termination, $F$ is connected: if it were disconnected, we could translate one component far enough to change its distance from another component without changing any queried distance. Thus $F$ is a spanning tree and accounts for exactly $n-1$ forest queries. Write $R$ for the number of extra queries, $m=|M|$, and $\ell$ for the number of leaves of $F$ that are unmatched in $M$. The first forest query enters $M$, so $m\geq 1$. Deleting the $m$ matching edges from the tree leaves $m+1$ regions, each a proper subset of the vertices.

\begin{lemma}\label{lem:adaptive-region-query}
For each region $S$, some extra query has exactly one endpoint in $S$.
\end{lemma}
\begin{proof}
Suppose some region $S$ has no extra query with exactly one endpoint in $S$. Starting from the adversary's final placement $x$, translate every vertex in $S$ by $-2\tau(S)$ and leave all other vertices fixed. Denote the resulting placement by $x'$. Every query with both endpoints in $S$ or both outside $S$ has the same answer in $x$ and $x'$. This accounts for all extra queries.

It remains to check the forest edges leaving $S$. Each such edge belongs to $M$, since $S$ is a component of $F-M$. Write it as $u\bar u$ with $u\in S$. By \Cref{eq:adaptive-orientation}, $x_u-x_{\bar u}=\tau(S)$, so after the translation $x'_u-x'_{\bar u}=\tau(S)-2\tau(S)=-\tau(S)$. Thus the edge still has length one. It follows that $x'$ realizes all the answers, and since it realizes the prescribed lengths of the spanning tree $F$, it is injective by \Cref{lem:adaptive-injectivity}.

Finally, $x$ and $x'$ are not congruent. Both $S$ and its complement are nonempty, and since $n\geq 3$, one of them contains at least two vertices. A translation taking $x$ to $x'$ is impossible because the vertices in $S$ move while those outside $S$ stay fixed. A reflection is also impossible because it would reverse the order of the two vertices on the same side, whereas their order is unchanged. The algorithm therefore receives the same answers on two noncongruent placements, contradicting correctness.
\end{proof}

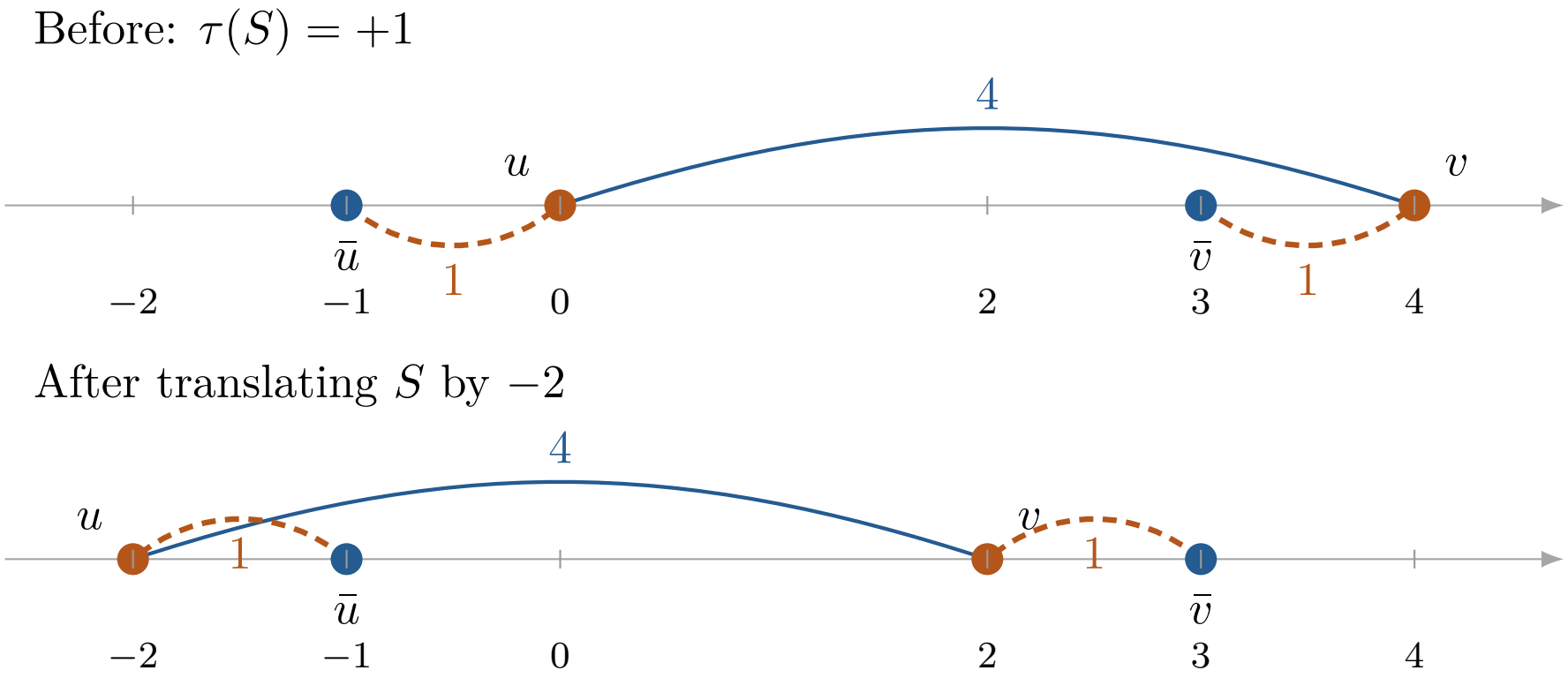
\begin{figure}[H]
\centering
\begin{tikzpicture}[x=1.6cm,y=1cm,font=\small]
 \foreach \row/\ux/\vx/\title in {0/0/4/{Before: \(\tau(S)=+1\)},-2.65/-2/2/{After translating \(S\) by \(-2\)}}{
 \begin{scope}[shift={(0,\row)}]
  \draw[black!35,-{Latex}] (-2.6,0)--(4.7,0);
  \node[anchor=west] at (-2.55,1.3) {\title};
  \draw[advforest] (\ux,0) to[bend left=18] node[above] {\(4\)}(\vx,0);
  \draw[advmatched] (-1,0) to[bend right=40] node[below] {\(1\)}(\ux,0);
  \draw[advmatched] (3,0) to[bend right=40] node[below] {\(1\)}(\vx,0);
  \node[advvertex,label={below:\(\bar u\)}] at (-1,0) {};
  \node[advvertex,label={below:\(\bar v\)}] at (3,0) {};
  \node[advvertex,fill=opOrange,label={above left:\(u\)}] at (\ux,0) {};
  \node[advvertex,fill=opOrange,label={above right:\(v\)}] at (\vx,0) {};
  \foreach \pos in {-2,-1,0,2,3,4}{\draw[black!40] (\pos,-.07)--(\pos,.07);
    \node[font=\scriptsize,below=14pt] at (\pos,0) {\(\pos\)};}
 \end{scope}
 }
\end{tikzpicture}
\caption{Translating the region $S=\{u,v\}$ (orange) two units to the left moves $(x_u,x_v)$ from $(0,4)$ to $(-2,2)$, while the mates $\bar u$ and $\bar v$ remain at $-1$ and $3$. The edge $uv$ retains length $4$, and both matching edges retain length $1$. An extra query $u\bar v$ distinguishes the two placements: its answer changes from $3$ to $5$.}
\label{fig:adaptive-region-shift}
\end{figure}

Figure~\ref{fig:adaptive-region-shift} illustrates the region translation in the proof. Each unit boundary edge reverses its signed displacement, while the edges inside the translated region retain their signed differences.

\begin{lemma}\label{lem:adaptive-leaf-query}
For each unmatched leaf $v$ of $F$, some extra query is incident with $v$.
\end{lemma}
\begin{proof}
Let $v$ be an unmatched leaf with unique tree neighbor $w$, and suppose that no extra query is incident with $v$. Then $vw$ is the only queried pair containing $v$. Reflect $v$ across $w$ by replacing $x_v$ with $2x_w-x_v$. This preserves the distance from $v$ to $w$, and every other queried pair has both endpoints fixed. The new placement therefore gives the same answers. It is injective by \Cref{lem:adaptive-injectivity}, since it still realizes all forest lengths.

Since $n\geq 3$, at least two distinct labeled points remain fixed. The only isometry of the line fixing both is the identity, but $v$ has moved since $x_v\ne x_w$. Thus the two placements are noncongruent, contradicting correctness.
\end{proof}

\begin{figure}[H]
\centering
\begin{tikzpicture}[x=1cm,y=1cm,font=\small]
 \foreach \row/\gx/\glab/\heading in {0/8/{35}/{Before},-2.5/-1/{-21}/{After reflecting \(g\) about \(c\)}}{
 \begin{scope}[shift={(0,\row)}]
  \draw[black!35,-{Latex}] (-1.75,0)--(8.8,0);
  \node[anchor=west] at (-1.7,1.4) {\heading};
  \foreach \pos/\name/\val in {1/a/{-1},2/b/0,3/d/6,4/c/7,5/f/20,6/e/21}{
   \node[advvertex,label={above:\(\name\)},label={below:\(\val\)}] at (\pos,0) {};
  }
  \node[advvertex,fill=opOrange,label={above:\(g\)},label={below:\(\glab\)}] at (\gx,0) {};
  \draw[advforest] (4,0) .. controls (4,1.05) and (\gx,1.05) .. node[above] {\(28\)}(\gx,0);
 \end{scope}
 }
\end{tikzpicture}
\caption{Reflecting the unmatched leaf $g$ across its neighbor $c$ moves $g$ from $35$ to $-21$. Its distance from $c$ remains $28$, and every other label stays fixed. The points are shown in coordinate order, with spacing adjusted for readability.}
\label{fig:adaptive-leaf-reflection}
\end{figure}
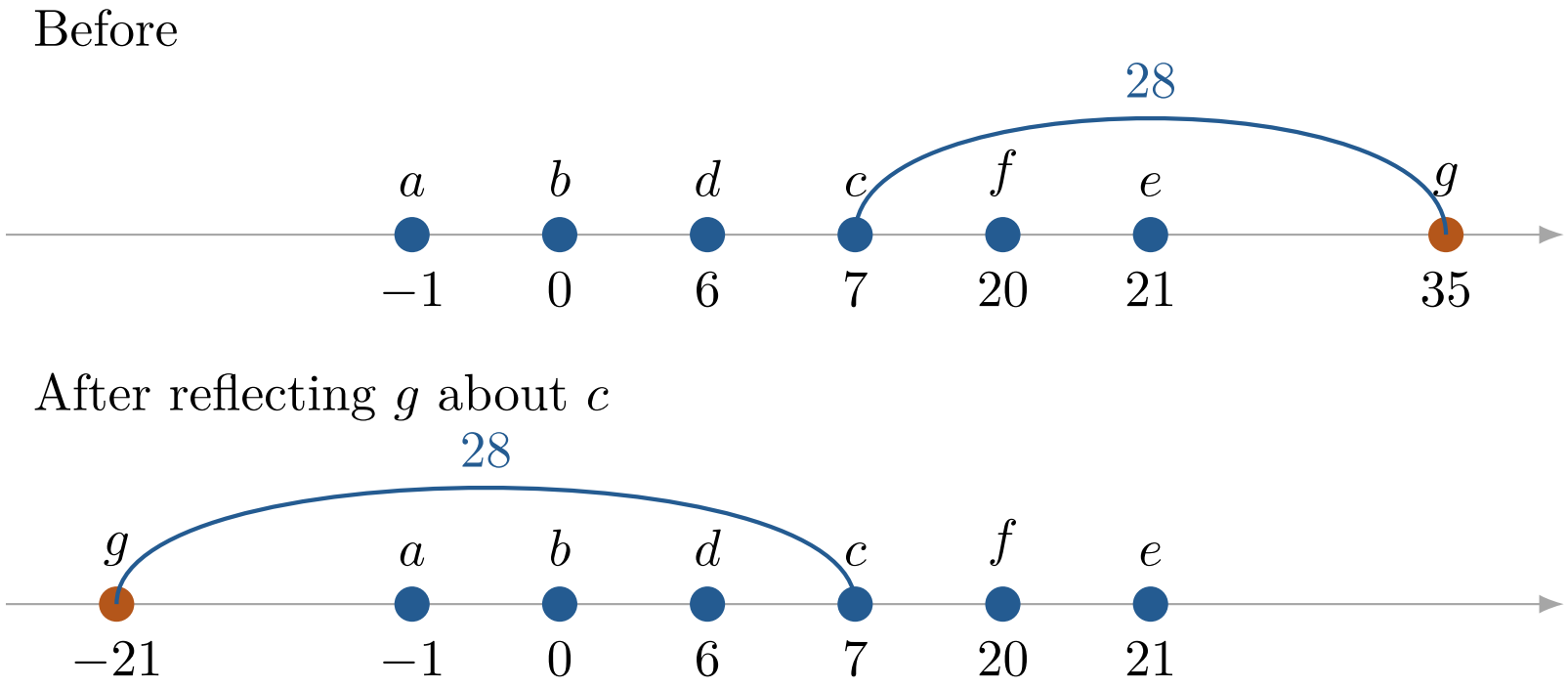

Figure~\ref{fig:adaptive-leaf-reflection} shows the other ambiguity used in the count: an unmatched leaf can move while every other label stays fixed.

\begin{corollary}\label{cor:adaptive-extra-count}
When the algorithm terminates on the adversarial transcript, $m+1\leq 2R$ and $\ell\leq 2R$.
\end{corollary}
\begin{proof}
The $R$ extra queries have $2R$ endpoints, counted with multiplicity. By \Cref{lem:adaptive-region-query}, each of the $m+1$ regions contains at least one such endpoint. Since the regions are disjoint, $m+1\leq 2R$. By \Cref{lem:adaptive-leaf-query}, each of the $\ell$ unmatched leaves occurs as an endpoint, so $\ell\leq 2R$. An endpoint at an unmatched leaf counts towards both bounds.
\end{proof}

\subsubsection{A tree inequality for maximal matchings}\label{sec:adaptive-tree}

By \Cref{cor:adaptive-extra-count}, the number of extra queries bounds both $m+1$ and $\ell$. To obtain a lower bound on the number of extra queries in terms of $n$, we use the following inequality.

\begin{lemma}\label{lem:adaptive-tree}
Let $F$ be a tree on $n\geq 2$ vertices with a maximal matching of size $m$ and $\ell$ unmatched leaves. Then $n\leq 3m+\ell-1$.
\end{lemma}
\begin{proof}
Let $M$ be the matching, let $U$ be the set of unmatched vertices, and write $u=|U|=n-2m$. The set $U$ is independent, since an edge between two unmatched vertices could be added to $M$.

Contract each edge of $M$, as illustrated in \Cref{fig:adaptive-matching-contraction}.
\begin{figure}[H]
\centering
\begin{tikzpicture}[x=1cm,y=1cm,font=\small,
 unmatched/.style={circle,draw=opOrange,thick,fill=white,inner sep=2.6pt},
 contracted/.style={rectangle,fill=opBlue,inner sep=3pt}]
\begin{scope}[shift={(-.8,0)}]
 \node[font=\bfseries] at (2.6,1.05) {(a) The tree \(F\)};
 \foreach \i/\name in {0/s,1/a_1,2/a_2,3/z,4/b_1,5/b_2,6/c_1,7/c_2,8/t}{
  \coordinate (v\i) at ({.65*\i},0);
 }
 \draw[advforest] (v0)--(v1) (v2)--(v3)--(v4) (v5)--(v6) (v7)--(v8);
 \draw[advmatched] (v1)--(v2) (v4)--(v5) (v6)--(v7);
 \foreach \i/\name in {1/a_1,2/a_2,4/b_1,5/b_2,6/c_1,7/c_2}{
  \node[advvertex,label={above:\(\name\)}] at (v\i) {};
 }
 \foreach \i/\name/\degree in {0/s/1,3/z/2,8/t/1}{
  \node[unmatched,label={above:\(\name\)},label={below=4pt:\(d=\degree\)}] at (v\i) {};
 }
 \node[align=center] at (2.6,-1.0) {\(n=9,\quad m=3,\quad u=3,\quad\ell=2\)};
\end{scope}
\draw[-{Latex},thick,black!60] (5.65,0)--(6.65,0);
\node[align=center,font=\scriptsize] at (6.15,.65) {Contract\\\(M\)};
\begin{scope}[shift={(7.95,0)}]
 \node[font=\bfseries] at (2.25,1.05) {(b) The contracted tree};
 \draw[advforest] (0,0)--(.9,0)--(1.8,0)--(2.7,0);
 \draw[thick,black!45] (2.7,0)--(3.6,0);
 \draw[advforest] (3.6,0)--(4.5,0);
 \foreach \pos/\name in {.9/A,2.7/B,3.6/C}{
  \node[contracted,label={above:\(\name\)}] at (\pos,0) {};
 }
 \foreach \pos/\name/\degree in {0/s/1,1.8/z/2,4.5/t/1}{
  \node[unmatched,label={above:\(\name\)},label={below=4pt:\(d=\degree\)}] at (\pos,0) {};
 }
 \node[align=center] at (2.25,-1.0) {\(m+u=6\) vertices\\\(m+u-1=5\) edges};
\end{scope}
\node[unmatched] at (.4,-1.85) {};
\node[anchor=west] at (.65,-1.85) {unmatched vertex};
\draw[advmatched] (4.6,-1.85)--(5.25,-1.85);
\node[anchor=west] at (5.4,-1.85) {edge of \(M\)};
\node[contracted] at (8.45,-1.85) {};
\node[anchor=west] at (8.7,-1.85) {contracted pair};
\end{tikzpicture}
\caption{Contracting the three matching edges preserves the degrees of the unmatched vertices $s,z,t$. In the contracted tree, four edges have exactly one endpoint in $U=\{s,z,t\}$, and the grey edge $BC$ has none. Thus the degree sum on $U$ is $1+2+1=4$, while the contracted tree has five edges.}
\label{fig:adaptive-matching-contraction}
\end{figure}
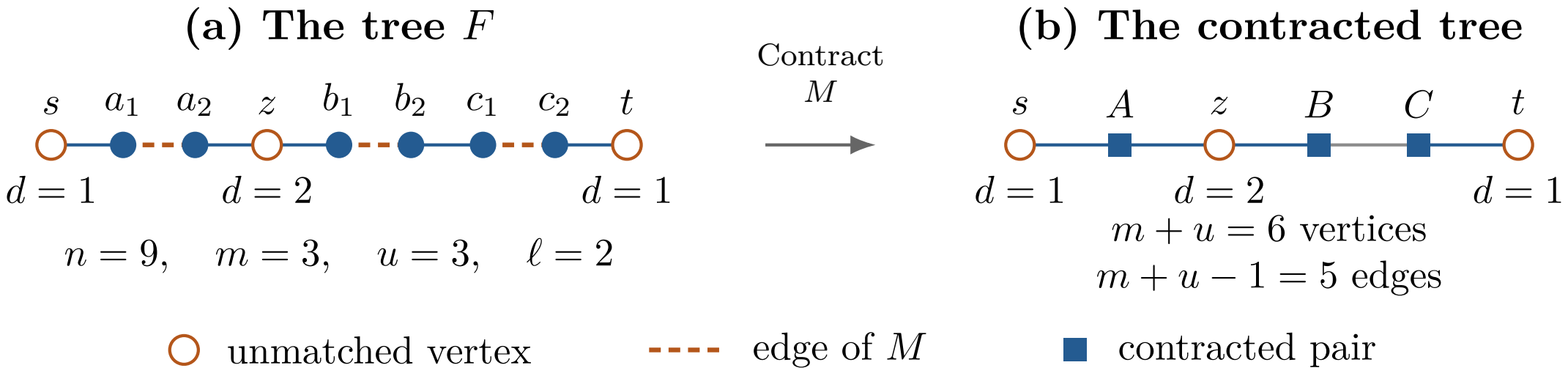
The resulting tree has one vertex for each matching edge and one for each unmatched vertex, hence $m+u$ vertices and $m+u-1$ edges. Each vertex in $U$ retains its degree, since two of its neighbors cannot be the endpoints of a matching edge without forming a triangle in $F$. Moreover, $U$ remains independent, so each edge of the contracted tree contributes at most once to the degree sum on $U$.

Of the $u$ vertices in $U$, the $\ell$ leaves have degree one and the remaining vertices have degree at least two. Therefore
\[
2u-\ell\leq \sum_{v\in U}d_F(v)\leq m+u-1.
\]
It follows that $u\leq m+\ell-1$, and hence $n=2m+u\leq 3m+\ell-1$.
\end{proof}

\subsubsection{Completing the proof}\label{sec:adaptive-completion}

\begin{proof}[Proof of \Cref{thm:adaptive-lower}]
The matching $M$ is maximal in $F$, since every forest edge outside $M$ had a matched endpoint when it was added, and that endpoint remains matched. At termination, $F$ is a spanning tree. By \Cref{cor:adaptive-extra-count}, we have $m\leq 2R-1$ and $\ell\leq 2R$. Substituting these bounds into \Cref{lem:adaptive-tree} gives
\[
n\leq 3m+\ell-1\leq 3(2R-1)+2R-1=8R-4.
\]
Thus the algorithm makes at least $\ceil{(n+4)/8}$ extra queries. Together with the $n-1$ forest queries, this gives at least
\[
B=n-1+\ceil{\frac{n+4}{8}}=\ceil{\frac{9n-4}{8}}
\]
queries. By \Cref{lem:adaptive-online}, some placement realizes the first $B$ answers, so the deterministic algorithm makes at least $B$ queries on that placement.
\end{proof}

\subsection{The Fully Adaptive Upper Bound}\label{sec:adaptive-upper}

We prove \Cref{thm:ubmain}. Recall from \Cref{def:algorithm-models} that
$\qad(n)$ is the minimum worst-case number of distance queries for a
deterministic adaptive algorithm on $n$ labels.

\begin{theorem}\label{thm:adaptive-upper}
For every positive integer $n$,
\[
 \qad(n)\leq \frac{11n}{9}+O(1).
\]
\end{theorem}

\subsubsection{Overview of the construction}\label{sec:upper-overview}

Write $\pi(i)$ for the coordinate of label $i$ in the placement of
\Cref{def:point-placement}. We write $ij$ for the pair queried and
$|ij|=|\pi(i)-\pi(j)|$ for its distance. The construction uses a fixed
root $r$ and fixed \emph{anchors} $s_1,\ldots,s_{81}$. The distance $|rs_1|$ fixes the coordinate frame once we require $\pi(r)=0$ and $\pi(s_1)>0$.
Section~\ref{sec:upper-init} gives the initialization and handles small $n$.

\begin{tcolorbox}[title={Notation}]
\begin{itemize}
\item A label is \emph{located} if its coordinate is the same in every
injective placement consistent with the answers in this frame. A label
is \emph{fresh} until it first appears in a query.
\item Each iteration uses a star on four fresh labels. One label is the
centre $v$ and the other three are its \emph{star leaves}. The edge from
$v$ to each leaf is its \emph{spoke}.
\item A label $t$ \emph{hangs at} a located label $s$ if $st$ is its
only queried edge. Its \emph{radius} is $g=|st|$, so its candidate
coordinates are $\pi(s)-g$ and $\pi(s)+g$. A \emph{root neighbour} hangs
at $r$, and an \emph{auxiliary vertex} hangs at an anchor.
\item To \emph{close} a path, query its far endpoint against a chosen
auxiliary vertex, called its \emph{closer}. A \emph{reserve pair}
consists of two labels $p,q$ with known distance $D=|pq|$.
\item Distinct labels $i,j$ are \emph{twins about $s$} if $|si|=|sj|$.
By injectivity, $\pi(j)=2\pi(s)-\pi(i)$. Thus locating $s$ and one twin
locates the other.
\end{itemize}
\end{tcolorbox}

\begin{figure}[!htb]
\centering
\begin{tikzpicture}[
    x=1cm, y=1cm, font=\small,
    located/.style={circle, draw=blue!55!black, fill=blue!55!black, inner sep=0pt, minimum size=4.5pt},
    hanging/.style={rectangle, draw=blue!55!black, fill=white, thin, inner sep=0pt, minimum size=4pt},
    unlocated/.style={circle, draw=blue!55!black, fill=white, thin, inner sep=0pt, minimum size=4.5pt},
    known/.style={draw=black!45, thin}
]
\node[located,label=above:$r$] (r) at (0,0) {};
\node[hanging,label=below:$x_1$] (xfirst) at (-0.65,-0.8) {};
\node[hanging,label=below:$x_{23}$] (xlast) at (0.65,-0.8) {};
\draw[known] (r) to (xfirst);
\draw[known] (r) to (xlast);
\node at (0,-0.8) {$\cdots$};

\foreach \i/\pos in {1/3.0,81/6.3} {
    \begin{scope}[xshift=\pos cm]
        \node[located,label=above:$s_{\i}$] (s) at (0,0) {};
        \node[hanging,label=below:{$t_{\i,1}$}] (tfirst) at (-0.65,-0.8) {};
        \node[hanging,label=below:{$t_{\i,243}$}] (tlast) at (0.65,-0.8) {};
        \draw[known] (s) to (tfirst);
        \draw[known] (s) to (tlast);
        \node at (0,-0.8) {$\cdots$};
    \end{scope}
}
\node at (4.65,0) {$\cdots$};

\node[unlocated,label=below:$p$] (p) at (8.2,-0.4) {};
\node[unlocated,label=below:$q$] (q) at (9.3,-0.4) {};
\draw[known] (p) to node[above,text=black!60] {$D$} (q);
\end{tikzpicture}
\caption{The initial configuration for one iteration. Each edge shown has already been queried.
The root neighbours $x_j$ hang at $r$, the auxiliary vertices $t_{i,j}$
hang at anchor $s_i$, and the reserve pair $p,q$ has distance $D=|pq|$.}
\label{fig:adaptive-upper-initial-configuration}
\end{figure}
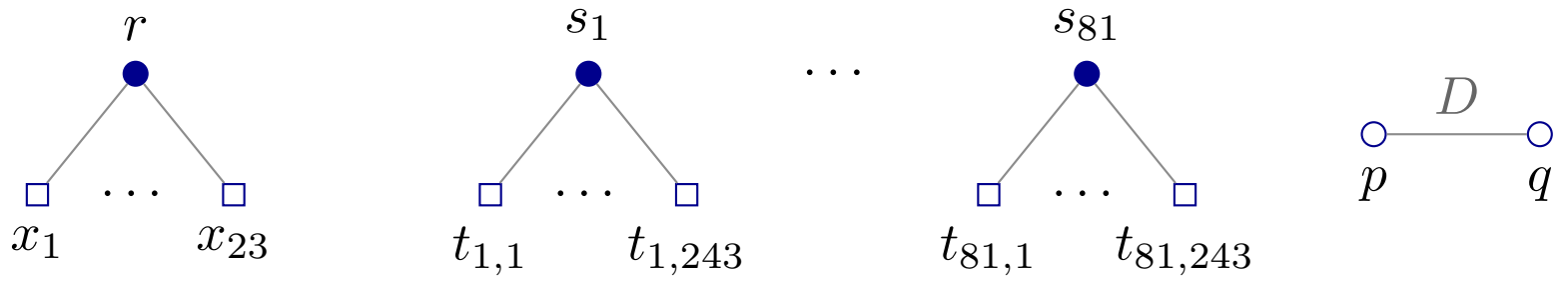

At the start of each iteration the root and anchors are located.
There are $23$ root neighbours, $243$ auxiliary vertices at each anchor,
and one reserve pair (\Cref{fig:adaptive-upper-initial-configuration}).
The root, the anchors, the labels hanging at them, and the reserve labels
are all distinct. The proof of \Cref{lem:upper-iteration} explains why $23$ root neighbours
suffice, using the forbidden radii of \Cref{lem:upper-two-extensions}.
The anchor and auxiliary counts come from \Cref{lem:upper-closer-supply}.

To join the star to the root, we choose a root neighbour using the
three spoke lengths. The joining distance then determines which path to close. We choose a \emph{safe} path so that locating its
endpoints also locates its internal vertices
(\Cref{def:upper-safe} and \Cref{lem:upper-safe}). The closing query determines
the far endpoint and its closer (\Cref{lem:upper-closing}).
If a star leaf still needs to be recovered, a second path through the
reserve pair finishes the iteration. We call this the \emph{child
completion}. Section~\ref{sec:upper-iteration} gives the steps, illustrated
in \Cref{fig:upper-group}. Each closing accounts for one query beyond
the number of fresh labels introduced (\Cref{lem:upper-iteration}).

\subsubsection{Paths determined by their endpoints}\label{sec:upper-paths}

A choice of signs for the edge lengths of a path specifies the displacement
from its first endpoint to its last. If two sign choices give the same
displacement, the signed lengths on the edges where they differ sum to
zero. In an injective placement these edges cannot form a consecutive
block, since the endpoints of that block would coincide.

\begin{samepage}
\begin{definition}[Safe lengths]\label{def:upper-safe}
A list $L=(\ell_1,\ldots,\ell_m)$ of positive lengths is \emph{safe} if $\sum_{i\in I}\varepsilon_i\ell_i\ne0$ for every nonempty subset $I\subseteq\{1,\ldots,m\}$ which is not an interval of consecutive indices, and every choice $\varepsilon_i\in\{-1,1\}$. A queried path is safe if its ordered length list is safe.
\end{definition}
\end{samepage}

The following lemma gives the safety tests used in Steps~\ref{step:upper-b}--\ref{step:upper-d} of the iteration.

\begin{lemma}[Safe paths and short tests]\label{lem:upper-safe}
Let $P$ be a path with prescribed positive edge lengths, listed in path order. With safety as in \Cref{def:upper-safe}, the following hold.
\begin{enumerate}
    \item If $P$ is safe, then any two injective realizations of $P$ that agree at both endpoints agree at every vertex.
    \item Every path with at most two edges is safe. A path with three edges of lengths $(c,b,a)$ is safe if and only if $c\ne a$.
    \item For positive $c,b,a$, put
    \begin{equation}\label{eq:upper-F}
        F(c,b,a)=
        \bigl(\{c,c+a,|c-a|\}\cup\{b,b+c,|b-c|\}\bigr)\setminus\{0\}.
    \end{equation}
    A path with lengths $(c,b,a,d)$ is safe if and only if $c\ne a$ and
    $d\notin F(c,b,a)$.
\end{enumerate}
\end{lemma}
\begin{proof}
Assume $P$ is safe and write its vertices as $v_0,\ldots,v_m$ in path order. Consider two injective
realizations $\pi,\pi'$ that agree at both endpoints. Let
$\delta_i=\pi(v_i)-\pi(v_{i-1})$, and let $I$ index the edges where
$\pi'$ takes the opposite signed step. Equality at the endpoints gives
\[
  2\sum_{i\in I}\delta_i
  =\bigl(\pi(v_m)-\pi(v_0)\bigr)-\bigl(\pi'(v_m)-\pi'(v_0)\bigr)=0 .
\]
If $I=\{j,\ldots,k\}$, its sum telescopes to $\pi(v_k)-\pi(v_{j-1})$,
which is nonzero by injectivity. If $I$ is nonempty and is not an
interval, its sum is nonzero by safety. Thus $I$ is empty and the
realizations agree at every vertex.

For at most two edges every nonempty index set is an interval. For
three edges the only exception is $\{1,3\}$, whose lengths cancel
exactly when $c=a$. The same obstruction persists after appending a
fourth edge. When $c\ne a$, a noninterval set witnessing failure must
contain index $4$. The possibilities and their positive forbidden values
of $d$ are
\[
\begin{array}{c|c@{\qquad}c|c}
 I & d & I & d\\ \hline
 \{1,4\} & c & \{1,3,4\} & c+a,\ |c-a|\\
 \{2,4\} & b & \{1,2,4\} & c+b,\ |c-b|
\end{array}
\]
where zero is discarded. Together these give \Cref{eq:upper-F}.
\end{proof}

In particular, $a=d$ does not by itself obstruct safety of $(c,b,a,d)$. If the actual displacements along a consecutive block sum to zero, its two end vertices coincide. Injectivity rules this out.

\subsubsection{Choosing the root neighbour}\label{sec:upper-root-choice}

Let $u$ be the star leaf chosen in Step~\ref{step:upper-a} of
Section~\ref{sec:upper-iteration}. Write $a=|uv|$ and let $d,e$ be the
other two spoke lengths, in either order. Step~\ref{step:upper-b} chooses
a root neighbour $x$ of radius $c=|rx|$ before learning the joining
distance $b=|xu|$. The path $r,x,u,v$ then has lengths $(c,b,a)$.

\begin{observation}\label{obs:upper-extension-test}
A remaining spoke of length $\lambda\in\{d,e\}$ \emph{passes} if
$\lambda\notin F(c,b,a)$ from \Cref{eq:upper-F}, and \emph{fails}
otherwise. By \Cref{lem:upper-safe},
the extension of $r,x,u,v$ by this spoke is safe exactly when $c\ne a$
and the spoke passes.
\end{observation}

The two parts of $F(c,b,a)$ in \Cref{eq:upper-F} explain the exclusions in \Cref{eq:upper-C} below.
Exclude $a$ to make the three-edge prefix safe. Exclude $d,e$ and their
sums and absolute differences with $a$ so that neither spoke length lies
in $\{c,c+a,|c-a|\}$. The four remaining exclusions ensure that two
\emph{distinct} spoke lengths cannot both lie in $\{b,b+c,|b-c|\}$,
whatever joining distance is returned.

\begin{lemma}[Two extensions]\label{lem:upper-two-extensions}
For positive $a,d,e$, define the following set of at most eleven positive values:
\begin{equation}\label{eq:upper-C}
\begin{split}
 C(a,d,e)=\{&a,d,e,a+d,|a-d|,a+e,|a-e|,\\
             &d+e,|d-e|,(d+e)/2,|d-e|/2\}\setminus\{0\}.
\end{split}
\end{equation}
If $c>0$ and $c\notin C(a,d,e)$, then $c\ne a$ and, for every $b>0$,
\[
 d\notin F(c,b,a)\quad\hbox{or}\quad
 e\notin F(c,b,a)\quad\hbox{or}\quad d=e.
\]
\end{lemma}
\begin{proof}
The exclusion of $a$ gives $c\ne a$. Moreover,
\[
  d\in\{c,c+a,|c-a|\}
  \quad\Longrightarrow\quad
  c\in\{d,a+d,|a-d|\},
\]
contrary to $c\notin C(a,d,e)$. The same argument applies to $e$. Thus, if both extensions fail, then
\[
  d,e\in\{b,c+b,|c-b|\}.
\]
Suppose $d\ne e$. There are three possibilities:
\[
  \begin{array}{c|c}
   \{d,e\} & \text{necessary value of }c\\ \hline
   \{b,c+b\} & |d-e|\\
   \{b,|c-b|\} & d+e\text{ or }|d-e|\\
   \{c+b,|c-b|\} & (d+e)/2\text{ or }|d-e|/2
  \end{array}
\]
Every possibility contradicts $c\notin C(a,d,e)$.
Thus both extensions can fail only when $d=e$.
\end{proof}

\subsubsection{Determining a path endpoint with one additional query}\label{sec:upper-closing}

Let $L=(\ell_1,\ldots,\ell_m)$ be the lengths of a path from a located
vertex $R$ to $h$. We choose an auxiliary vertex $t$ so that different
ordered pairs of candidate coordinates for $h,t$ give different distances.
The answer to $ht$ then identifies both coordinates.

The \emph{formal endpoint candidates} are the coordinates
$E=\pi(R)+\sum_i\sigma_i\ell_i$ with $\sigma_i\in\{-1,1\}$. This list
includes sign choices that may cause a collision on the path. Put
\begin{equation}\label{eq:sigmal}
 \Sigma_0(L)=\left\{\sum_i\varepsilon_i\ell_i:
              \varepsilon_i\in\{-1,0,1\}\right\},
 \qquad \Sigma(L)=\Sigma_0(L)\cap(0,\infty).
\end{equation}
The midpoints of two formal candidates, allowing the same candidate twice,
form exactly $\pi(R)+\Sigma_0(L)$. Their positive half-distances form
exactly $\Sigma(L)$. Indeed, for two sign choices $\sigma,\tau$, each
coefficient $(\sigma_i+\tau_i)/2$ in the midpoint can independently take
any value in $\{-1,0,1\}$. The same holds for $(\sigma_i-\tau_i)/2$ in
the half-difference. By symmetry,
$2|\Sigma(L)|=|\Sigma_0(L)|-1\le 3^m-1$.

In \Cref{lem:upper-closing}, condition~\Cref{cond:upper-anchor} excludes an endpoint midpoint at the anchor, \Cref{cond:upper-radius}
excludes an endpoint half-distance equal to the radius of the closer, and
\Cref{cond:upper-closer} excludes an endpoint midpoint at either candidate for the closer.

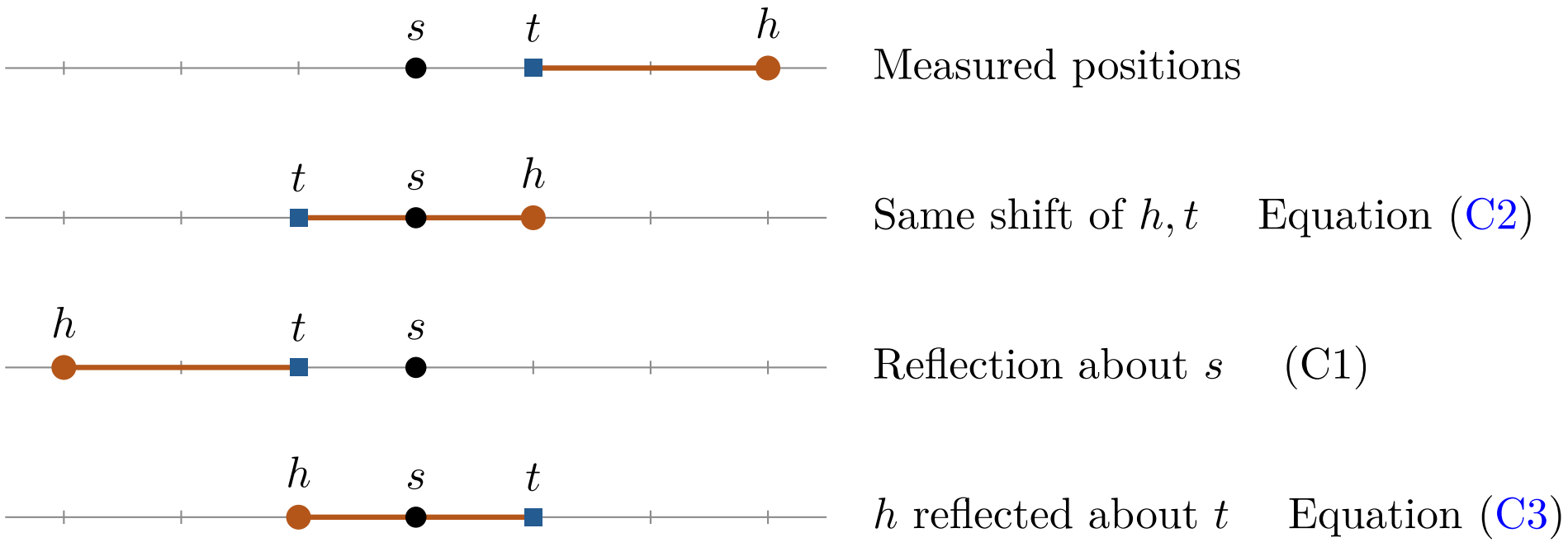
\begin{figure}[!htb]
\centering
\begin{tikzpicture}[x=.47cm,y=.60cm,font=\small]
\foreach \row/\aux/\tip/\descr in {
  6/2/6/{Measured positions},
  4/-2/2/{Same shift of $h,t$ \quad \Cref{cond:upper-radius}},
  2/-2/-6/{Reflection about $s$ \quad (C1)},
  0/2/-2/{$h$ reflected about $t$ \quad \Cref{cond:upper-closer}}}{
  \draw[black!45] (-7,\row)--(7,\row);
  \foreach \k in {-6,-4,-2,0,2,4,6}
     \draw[black!45] (\k,\row) ++(0,-.09)--++(0,.18);
  \draw[very thick,opOrange] (\aux,\row)--(\tip,\row);
  \node[circle,fill=black,inner sep=1.7pt,label=above:{$s$}] at (0,\row) {};
  \node[rectangle,fill=opBlue,inner sep=2pt,label=above:{$t$}] at (\aux,\row) {};
  \node[circle,fill=opOrange,inner sep=2pt,label=above:{$h$}] at (\tip,\row) {};
  \node[anchor=west] at (7.5,\row) {\descr};
}
\end{tikzpicture}
\caption{All four rows give the same distances $|st|$ and $|ht|$.
Starting from the first row, the three alternatives are excluded in the
order used in the proof of \Cref{lem:upper-closing}.}
\label{fig:upper-closing-cases}
\end{figure}

\begin{lemma}[Closing a path]\label{lem:upper-closing}
Let $R=v_0,v_1,\ldots,v_m=h$ be a queried path of known lengths $L$, with $R$ located. Let $t$ hang at a located vertex $s$ and put $g=|st|$. Suppose
\begin{align}
 \pi(s)&\notin \pi(R)+\Sigma_0(L),                         \tag{C1}\label{cond:upper-anchor}\\
 g&\notin\Sigma(L),                                    \tag{C2}\label{cond:upper-radius}\\
 \pi(s)\pm g&\notin \pi(R)+\Sigma_0(L).                 \tag{C3}\label{cond:upper-closer}
\end{align}
The single query $ht$ locates $h$ and $t$. 
\end{lemma}
\begin{proof}
Suppose two candidate pairs $(E,Y)$ and $(E',Y')$ give the same
answer. Here $E,E'$ are formal endpoint candidates and
$Y,Y'\in\{\pi(s)-g,\pi(s)+g\}$.
The three possible ambiguities are illustrated in
\Cref{fig:upper-closing-cases}.
\begin{itemize}
\item If $Y\ne Y'$ and $E-Y=E'-Y'$, then $|E-E'|=|Y-Y'|=2g$,
contrary to \Cref{cond:upper-radius}.
\item If $Y\ne Y'$ and $E-Y=-(E'-Y')$, then $E+E'=Y+Y'=2\pi(s)$,
contrary to \Cref{cond:upper-anchor}.
\item If $Y=Y'$ and $E\ne E'$, then $Y = Y' = $ midpoint of $E,E'$, contrary to \Cref{cond:upper-closer}.
\end{itemize}
Thus the answer determines the pair. To recover it, enumerate the formal
endpoint candidates and the two closer coordinates and retain the pair
giving the measured distance. If the path is safe, take any injective
sign choice reaching the recovered endpoint. By \Cref{lem:upper-safe}
all such choices give the same internal coordinates.
\end{proof}

The coordinate of each path vertex is $\pi(R)$ plus the signed sum of
its prefix edges. Using zero coefficients on the remaining edges puts
that coordinate in $\pi(R)+\Sigma_0(L)$ by \Cref{eq:sigmal}. Thus \Cref{cond:upper-anchor} and
\Cref{cond:upper-closer} also keep $s,t$ and any twin of $t$ about $s$ off the path.

\begin{lemma}[Choosing a closer from the auxiliary collections]\label{lem:upper-closer-supply}
For a path of $m$ edges starting at a located $R$, at most $3^m-1$ located vertices other than $R$ violate \Cref{cond:upper-anchor}. At a fixed located anchor, at most $3^{m+1}-1$ hanging vertices violate \Cref{cond:upper-radius} or \Cref{cond:upper-closer}. Consequently, if $3^m$ anchors distinct from $R$ each have $3^{m+1}$ hanging auxiliary vertices, then some anchor $s$ and auxiliary vertex $t$ hanging at $s$ satisfy \Cref{cond:upper-anchor}--\Cref{cond:upper-closer} with $g=|st|$. In particular, $81$ such anchors with $243$ auxiliary vertices each suffice for a path of at most four edges.
\end{lemma}
\begin{proof}
The set $\pi(R)+\Sigma_0(L)$ contains at most $3^m$ points, including $\pi(R)$. Injectivity therefore excludes at most $3^m-1$ other located vertices by \Cref{cond:upper-anchor}. Among $3^m$ anchors distinct from $R$, at least one anchor $s$ satisfies \Cref{cond:upper-anchor}.

At $s$, at most two hanging labels have any specified radius. Thus \Cref{cond:upper-radius} excludes at most $2|\Sigma(L)|\leq3^m-1$ labels. Each point $y$ of $\pi(R)+\Sigma_0(L)$ can be a candidate only for the at most two labels of radius $|y-\pi(s)|$, so \Cref{cond:upper-closer} excludes at most $2\cdot3^m$ more labels. A union bound gives at most $3^{m+1}-1$ excluded labels. Among $3^{m+1}$ auxiliary vertices at $s$, at least one therefore satisfies both conditions. For $m\leq4$, the respective bounds are $80$ excluded anchors and $242$ excluded auxiliary vertices, proving the stated collection sizes suffice.
\end{proof}

\subsubsection{The iteration procedure}\label{sec:upper-iteration}

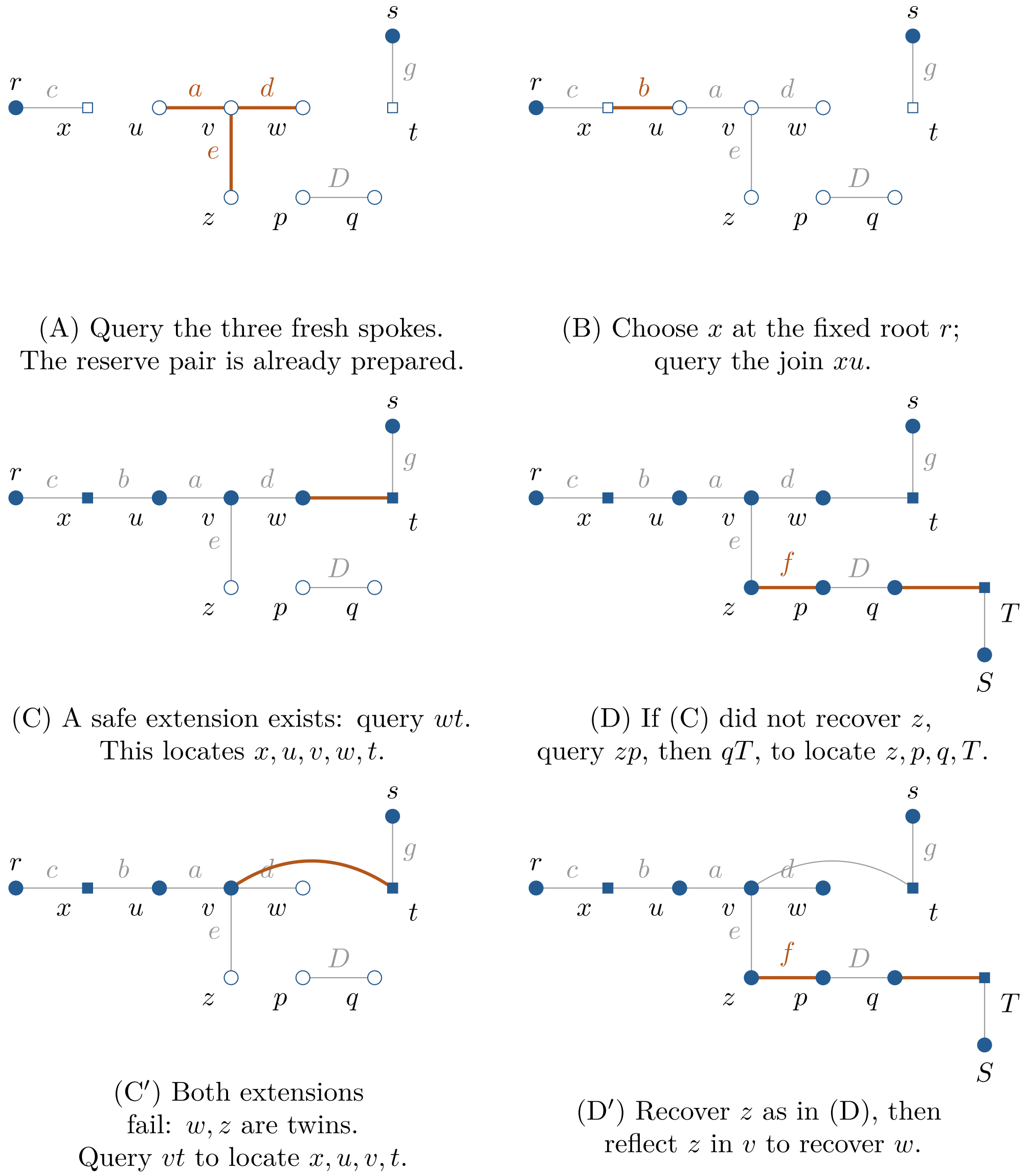
\begin{figure}[H]
\centering
\begin{tikzpicture}[x=.58cm,y=.58cm,font=\small,
 old/.style={thin,black!40}, new/.style={very thick,opOrange},
 dot/.style={circle,draw=opBlue,fill=white,inner sep=1.8pt},
 square/.style={rectangle,draw=opBlue,fill=white,inner sep=1.8pt}]
\foreach \step/\xx/\yy in {1/0/0,2/11.6/0,3/0/-8.7,4/11.6/-8.7,5/0/-17.4,6/11.6/-17.4}{
\begin{scope}[shift={(\xx,\yy)}]
 \coordinate (r) at (0,0); \coordinate (x) at (1.6,0);
 \coordinate (u) at (3.2,0); \coordinate (v) at (4.8,0);
 \coordinate (w) at (6.4,0); \coordinate (t) at (8.4,0);
 \coordinate (s) at (8.4,1.6); \coordinate (z) at (4.8,-2);
 \coordinate (p) at (6.4,-2); \coordinate (q) at (8,-2);
 \coordinate (T) at (10,-2); \coordinate (S) at (10,-3.5);
 \draw[old] (r)--node[above] {$c$}(x) (s)--node[right] {$g$}(t)
  (p)--node[above] {$D$}(q);
 \ifnum\step=1
  \draw[new] (u)--node[above] {$a$}(v)--node[above] {$d$}(w)
   (v)--node[left] {$e$}(z);
 \else
  \draw[old] (u)--node[above] {$a$}(v)--node[above] {$d$}(w)
   (v)--node[left] {$e$}(z);
  \ifnum\step=2
   \draw[new] (x)--node[above] {$b$}(u);
  \else
   \draw[old] (x)--node[above] {$b$}(u);
  \fi
 \fi
 \ifnum\step=3 \draw[new] (w)--(t); \fi
 \ifnum\step=4
  \draw[old] (w)--(t);
  \draw[new] (z)--node[above] {$f$}(p) (q)--(T);
 \fi
 \ifnum\step=5 \draw[new] (v) to[bend left=35] (t); \fi
 \ifnum\step=6
  \draw[old] (v) to[bend left=35] (t);
  \draw[new] (z)--node[above] {$f$}(p) (q)--(T);
 \fi
 \foreach \name in {r,s}{\node[dot,fill=opBlue,label=above:{$\name$}] at (\name) {};}
 \foreach \childstep in {4,6}{
  \ifnum\step=\childstep\relax
   \draw[old] (S)--(T);
   \node[dot,fill=opBlue,label=below:{$S$}] at (S) {};
   \node[square,fill=opBlue,label=below right:{$T$}] at (T) {};
  \fi
 }
 \foreach \name in {u,v,w,z,p,q}{\node[dot,label=below left:{$\name$}] at (\name) {};}
 \node[square,label=below left:{$x$}] at (x) {};
 \node[square,label=below right:{$t$}] at (t) {};
 \ifnum\step>2
  \foreach \name in {u,v}{\node[dot,fill=opBlue] at (\name) {};}
  \foreach \name in {x,t}{\node[square,fill=opBlue] at (\name) {};}
  \ifnum\step<5 \node[dot,fill=opBlue] at (w) {}; \fi
 \fi
 \ifnum\step=4
  \foreach \name in {z,p,q}{\node[dot,fill=opBlue] at (\name) {};}
 \fi
 \ifnum\step=6
  \foreach \name in {w,z,p,q}{\node[dot,fill=opBlue] at (\name) {};}
 \fi
 \ifnum\step=1 \def\paneltext{(A) Query the three fresh spokes.\\The reserve pair is already prepared.}\fi
 \ifnum\step=2 \def\paneltext{(B) Choose $x$ at the fixed root $r$;\\query the join $xu$.}\fi
 \ifnum\step=3 \def\paneltext{(C) A safe extension exists: query $wt$.\\This locates $x,u,v,w,t$.}\fi
 \ifnum\step=4 \def\paneltext{(D) If (C) did not recover $z$,\\query $zp$, then $qT$, to locate $z,p,q,T$.}\fi
 \ifnum\step=5 \def\paneltext{(C$'$) Both extensions fail: $w,z$ are twins.\\Query $vt$ to locate $x,u,v,t$.}\fi
 \ifnum\step=6 \def\paneltext{(D$'$) Recover $z$ as in (D), then\\reflect $z$ in $v$ to recover $w$.}\fi
 \node[align=center,text width=6.1cm,font=\small] at (5,-5.3) {\paneltext};
\end{scope}
}
\end{tikzpicture}
\caption[Steps of one iteration]{Steps~\ref{step:upper-a}--\ref{step:upper-d} of one iteration.
{\color{opOrange}Orange} edges are queried in the indicated step, and {\color{black!45}grey} edges were
queried earlier. Filled vertices are located. Squares denote root neighbours
or auxiliary vertices. Labels show the eventual choices, with $d=|vw|$
and $e=|vz|$ after interchanging $d,e$ if necessary. The closers $t,T$
hang at anchors $s,S$, which may coincide, and $g=|st|$. The primed
panels show the branch in which both extensions fail. In that branch
the child recovers $z$, giving $\pi(w)=2\pi(v)-\pi(z)$. Replacement queries are omitted.}
\label{fig:upper-group}
\end{figure}

Start with the configuration in \Cref{fig:adaptive-upper-initial-configuration}.
Figure~\ref{fig:upper-group} illustrates the steps below. A root neighbour
or auxiliary vertex remains available even if twin reflection has located it. To \emph{replace} a root neighbour or auxiliary
vertex, query a fresh label against the same root or anchor. To replace the
reserve pair, query the distance between two fresh labels. In each closing,
choose a closer satisfying \Cref{cond:upper-anchor}--\Cref{cond:upper-closer}
of \Cref{lem:upper-closing}. The path start, edge lengths, anchor coordinate
and closer radius are known at that point. Break ties by label order.

\begin{tcolorbox}[breakable,title={One iteration of the algorithm}]
\renewcommand{\theenumi}{\Alph{enumi}}
\renewcommand{\labelenumi}{\textbf{\theenumi.}}
\begin{enumerate}
\item\label{step:upper-a} Query the three spokes of a star with centre $v$ on four fresh
labels. If any spoke has the reserve distance $D$, choose one such leaf
as $u$. Otherwise choose any leaf as $u$. Write $a=|uv|$ and denote the
other two spoke lengths by $d,e$.
\item\label{step:upper-b} Choose a root neighbour $x$ whose radius
$c=|rx|$ avoids $C(a,d,e)$ in \Cref{eq:upper-C}.
Query $xu$ to obtain $b=|xu|$. Test each remaining spoke against
$F(c,b,a)$ in \Cref{eq:upper-F}, as in \Cref{obs:upper-extension-test}.
\item\label{step:upper-c} If at least one spoke passes, choose a passing leaf $w$ and call the other leaf
$z$. Close $r,x,u,v,w$ by querying $wt$ with a closer $t$.
If neither passes, name the two leaves $w,z$ and close $r,x,u,v$ by
querying $vt$ with a closer $t$. Recover the path and its closer.
Among the three star leaves, equal spoke lengths identify twins.
Recover any twin of a recovered leaf by reflection in $v$. Replace $x$ and $t$.
\item\label{step:upper-d} If Step~\ref{step:upper-c} recovered $z$, keep
the reserve pair and end the iteration. Otherwise query $zp$ to obtain
$f=|zp|$. Choose a closer $T$ for the child path $v,z,p,q$ with lengths
$(|vz|,f,D)$, and query $qT$. Recover the path and its closer, reflect
the remaining twin if needed, and replace $T$ and the reserve pair.
\end{enumerate}
\end{tcolorbox}

\begin{lemma}[One iteration]\label{lem:upper-iteration}
Suppose the configuration in \Cref{fig:adaptive-upper-initial-configuration} is available and at least nine fresh
labels remain. At the end of an iteration all four star labels and every
consumed collection label are located, and the starting configuration is
restored. Including replacements, the iteration introduces six fresh
labels in seven queries without child completion, or nine in eleven with
child completion.
\end{lemma}

\begin{proof}~
\begin{itemize}
    \item \emph{Main path.}
At most two root neighbours have any one radius. Thus the eleven
possible exclusions in \Cref{eq:upper-C} rule out at most $22$ of the
$23$ root neighbours.
Thus Step~\ref{step:upper-b} can choose $x$. By \Cref{lem:upper-two-extensions},
$c\ne a$, and if neither spoke passes then $d=e$. The shorter path
$r,x,u,v$ is safe by \Cref{lem:upper-safe}, and a passing spoke gives
a safe extension by \Cref{obs:upper-extension-test}.
\Cref{lem:upper-closer-supply} supplies $t$, and \Cref{lem:upper-closing}
locates the endpoint and $t$, so the whole main path is located. For the
longer path only $z$ can remain unlocated. For the shorter path, $w,z$
are twins. In either branch, once $\pi(z)$ is known every star leaf has
been recovered, either on the main path or by reflection.

\item \emph{Child path.}
Suppose Step~\ref{step:upper-c} did not recover $z$. Then $|vz|\ne D$, since otherwise
Step~\ref{step:upper-a} chose $u$ at that same radius and Step~\ref{step:upper-c} recovered $z$ as the
reflection of $u$ in $v$. Hence the outer lengths of $(|vz|,f,D)$ are
distinct, and the child path is safe by the three-edge test in
\Cref{lem:upper-safe}.
Step~\ref{step:upper-c} replaced $t$ before Step~\ref{step:upper-d}, so every anchor again has its full
auxiliary collection. The child path starts at the now located star centre $v$, which is distinct
from every anchor. Applying
\Cref{lem:upper-closer-supply,lem:upper-closing,lem:upper-safe} to the
child locates $z,p,q,T$. Reflection recovers $w$ if needed. Each consumed
collection label has now been replaced, and a skipped child leaves its
reserve pair available.

\item \emph{Count}:
Count a fresh label when it first appears in a query. Write $k=1$ if the
child is used and $k=0$ otherwise.
\[
\begin{array}{lcc}
 \text{contribution}&\text{fresh labels}&\text{queries}\\ \hline
 \text{star, main join and main closing}&4&3+1+1\\
 \text{replacements for }x,t&2&2\\
 \text{child join and child closing}&0&2k\\
 \text{replacements for }T\text{ and the reserve pair}&3k&2k\\ \hline
 \text{total}&N=6+3k&Q=7+4k
\end{array}
\]
The root neighbour, closers and reserve pair were counted when prepared.
The table charges their replacements even if a consumed label was
already located. Its totals give
$11N-9Q=3-3k\ge0$. \qedhere
\end{itemize}
\end{proof}

\subsubsection{Initialization and termination}\label{sec:upper-init}

\begin{proof}[Proof of \Cref{thm:adaptive-upper}]
For $n=1$ no query is needed. For $2\le n<19,799$, query one pair and
each other label against both members of that pair. The two-anchor
argument in the proof of \Cref{lem:two-anchors} locates a label from
its distances to two distinct located labels. Thus $2n-3$ queries
suffice in this range.

For $n\ge19,799$, query $rs_1$ to fix the frame as in
Section~\ref{sec:upper-overview}. Locate the other $80$ anchors by querying
each against $r$ and $s_1$. Query $23$ fresh labels against $r$, then
$243$ fresh labels against each anchor. Finally query $pq$ on two more
fresh labels to prepare the reserve pair. This gives the configuration
in \Cref{fig:adaptive-upper-initial-configuration} using $82+23+81\cdot243+2=19,790$ labels and
$161+23+81\cdot243+1=19,868$ queries.

This leaves at least nine fresh labels for the first iteration. While
at least nine remain, perform Steps~\ref{step:upper-a}--\ref{step:upper-d}
of Section~\ref{sec:upper-iteration}. By \Cref{lem:upper-iteration},
each iteration locates its consumed labels, restores the configuration,
and introduces at least six fresh labels. Eventually at most eight remain. Locate the unused
root neighbours by querying them against $s_1$, and the remaining
auxiliary vertices by querying them against $r$. Locate both reserve
labels and each remaining fresh label by querying them against $r,s_1$.
For each root neighbour or auxiliary vertex the first distance is
already known from its hanging edge. The two-anchor argument of
\Cref{lem:two-anchors} thus locates all remaining labels in
at most $23+81\cdot243+2(2+8)=19,726$ queries.

If iteration $j$ introduces $N_j$ fresh labels and uses $Q_j$ queries,
\Cref{lem:upper-iteration} gives $Q_j\le 11N_j/9$. Each fresh label is
counted once, so $\sum_j N_j\le n$. Including initialization and cleanup
gives $\qad(n)\le 11n/9+O(1)$.
\end{proof}

\section{Conclusion}\label{sec:concl}
Our results settle the deterministic nonadaptive query complexity of point placement on the line, while leaving a gap between the fully adaptive lower and upper bounds of $9n/8-O(1)$ and $11n/9+O(1)$.\footnote{During the preparation of this manuscript, GPT-6.2 Astra produced a candidate proof of the stronger lower bound $8n/7 - O(1)$. We have not yet been able to verify this proof yet, so we chose to present the weaker $9n/8 - O(1)$ bound instead.} In Appendix~\ref{app:four-round-upper}, we prove that four adaptive rounds suffice to attain the same upper bound. Determining the optimal adaptive query complexity remains open, as does understanding the tradeoff between the number of rounds and the number of queries.

\section{Acknowledgements}
N.S.M.~thanks Leszek G\k{a}sieniec, Bob Krekelberg, Alison Hsiang-Hsuan Liu, and Prudence W.H.~Wong for introducing him to this problem and for insightful preliminary discussions. These discussions were made possible by the Royal Society International Exchanges Grant ``Power of Knowledge in Explorable Uncertainty''.

\bibliographystyle{alpha}
\bibliography{bibo-full}

\clearpage
\appendix
\section{Proofs of known nonadaptive ingredients}\label{app:nonadaptive-proofs}
We collect here proofs of the published results used in Section~\ref{sec:model}, together with the supporting reductions and illustrations.

\subsection{Line rigidity and Cartesian products}\label{app:rigidity}
\begin{proof}[Proof of \Cref{thm:grid-rigid}]
We prove the complementary equivalence. First suppose $G$ is $S$-composite, and take an injective nontrivial grid realization $(\alpha_v,\beta_v)$ from Lemma~\ref{lem:product-grid}. Set
\[
 M=\max_{u,v}|\alpha_u-\alpha_v|,
 \qquad
 \delta=\min_{\beta_u\ne\beta_v}|\beta_u-\beta_v|.
\]
These quantities are well defined and $\delta>0$, since the vertex set is finite and the second coordinate varies. Choose $T>M/\delta$, and define
\begin{equation}\label{eq:folds}
 p(v)=\alpha_v+T\beta_v,\qquad q(v)=\alpha_v-T\beta_v.
\end{equation}
Both maps are injective. Indeed, if $\beta_u\ne\beta_v$, then $|T(\beta_u-\beta_v)|>M\geq|\alpha_u-\alpha_v|$, so neither the sum nor the difference can vanish. If $\beta_u=\beta_v$ and $u\ne v$, injectivity of the grid realization gives $\alpha_u\ne\alpha_v$.

On a horizontal edge, the signed differences in $p$ and $q$ agree; on a vertical edge they are negatives of each other. Thus $p,q$ are equivalent. If $q=p+c$, \Cref{eq:folds} makes every $\beta_v$ equal to $-c/(2T)$. If $q=-p+c$, it makes every $\alpha_v$ equal to $c/2$. Either possibility contradicts nontriviality. Hence $p,q$ are noncongruent injective realizations, so $G$ is not line rigid.

Conversely, suppose $p,q$ are equivalent, noncongruent injective line realizations. Set
\[
 \alpha_v=\frac{p(v)+q(v)}2,\qquad
 \beta_v=\frac{p(v)-q(v)}2.
\]
The map $v\mapsto(\alpha_v,\beta_v)$ is injective: equality of both coordinates implies equality of $p(v)=\alpha_v+\beta_v$. On each edge, equality of the absolute differences means that the signed differences of $p$ and $q$ either agree or are negatives. In the first case the endpoints have the same $\beta$ coordinate; in the second they have the same $\alpha$ coordinate. Thus this is a grid realization. A constant $\beta$ coordinate would give $q=p+c$, and a constant $\alpha$ coordinate would give $q=-p+c$. Noncongruence excludes both. The grid realization is therefore nontrivial, and Lemma~\ref{lem:product-grid} shows that $G$ is $S$-composite.
\end{proof}

\subsection{Matching cuts obstruct line rigidity}\label{app:matching-cut}

Recall the definition of matching cuts from \Cref{def:matching-cuts}. We also allow loopless multigraphs. Parallel edges are distinct edges, and degrees and edge counts include multiplicities. The definition of a matching cut applies unchanged; in particular, vertices joined by parallel edges must have the same color in a matching-cut coloring. Parallel edges created by vertex identifications are retained.

\begin{proof}[Proof of \Cref{lem:rigid-immune}]
Suppose $G$ has $n\geq3$ vertices and a matching cut with parts $A,B$. Exchange the parts if necessary so that $r=|A|\geq2$. Write $A=\{a_1,\ldots,a_r\}$, and let $I\subseteq\{1,\ldots,r\}$ index the vertices having a neighbor in $B$. For each $i\in I$, denote that neighbor by $b_i$. Since the cut is a matching, each $b_i$ is unique and these vertices are pairwise distinct. Write $u_1,\ldots,u_s$ for the remaining vertices of $B$, so $n=r+|I|+s$.

Define two placements by
\[
 p(a_i)=i,\qquad p(b_i)=n+i,\qquad p(u_\ell)=n+r+\ell,
 \qquad
 q(v)=\begin{cases}p(v),&v\in A,\\p(v)-2n,&v\in B.\end{cases}
\]
Within each part the coordinates are distinct. Moreover, $p(A)\subseteq[1,r]$ and $p(B)\subseteq[n+1,2n]$, whereas $q(A)=p(A)$ and $q(B)\subseteq[1-n,0]$. Thus both placements are injective, including across the cut.
Translating an entire part preserves all its internal edge lengths. Every cut edge is $a_ib_i$ for some $i\in I$, and its signed difference changes from $n$ to $-n$. Hence $p$ and $q$ are equivalent. This also covers an empty cut.
Any congruence taking $p$ to $q$ must fix the two distinct labeled points $a_1,a_2$, and is therefore the identity. But every vertex in the nonempty set $B$ moves by $-2n$. Thus $p$ and $q$ are not congruent, proving the contrapositive.
\end{proof}

\subsection{The matching-immune edge bound}\label{app:edge-bound}
The following reductions and terminal-graph lemma give the proof of \Cref{thm:immune-bound}.
\begin{lemma}[Reductions, adapted from {\cite[Lemma~2.1]{bfp10}}]\label{lem:reductions}
Let $G$ be a loopless matching-immune multigraph. Each applicable operation below produces a loopless matching-immune multigraph $G'$. If $n,m$ and $n',m'$ are the respective vertex and edge counts, then $m-m'\geq\tfrac32(n-n')$.
\begin{enumerate}
\item If $u,v$ are joined by $t\geq2$ parallel edges, identify $u,v$ and delete those $t$ edges. Then $n-n'=1$ and $m-m'=t$.
\item If $G$ is simple and contains a triangle, identify its three vertices and delete its three edges. Then $n-n'=2$ and $m-m'=3$.
\item If $G$ is simple and triangle-free and contains a four-cycle $uvwxu$, identify $u$ with $x$ and $v$ with $w$, and delete $ux,vw,wx$. Retain $uv$ and all other edges. Then $n-n'=2$ and $m-m'=3$.
\item If $G$ is simple, has no triangles or four-cycles, and contains an edge $uv$ with $d(u)=3$ and $d(v)=2$, write $N(u)=\{v,x,y\}$ and $N(v)=\{u,w\}$. Identify $u$ with $x$ and $v$ with $w$, and delete $ux,vw,uv$. Then $n-n'=2$ and $m-m'=3$.
\end{enumerate}
Parallel edges created by these operations are retained.
\end{lemma}

Before proving the lemma, we give a pictorial representation of each of the 4 operations below.

\begin{figure}[H]
\centering
\begin{tikzpicture}[x=1cm,y=1cm,font=\small,
 vertex/.style={circle,fill=opBlue,inner sep=3pt},
 retained/.style={thick,opBlue},
 removed/.style={thick,densely dashed,opOrange}]
\node[font=\bfseries] at (1,2.35) {Before: $G$};
\draw[retained] (0,0)--(1,1.5)--(2,0);
\draw[removed] (0,0) to[bend left=25] (2,0);
\draw[removed] (0,0)--(2,0);
\draw[removed] (0,0) to[bend right=25] (2,0);
\node[vertex,label=left:{$u$}] at (0,0) {};
\node[vertex,label=right:{$v$}] at (2,0) {};
\node[vertex,label=above:{$w$}] at (1,1.5) {};
\node[text=opOrange] at (1,-0.8) {$t=3$ parallel edges};
\node at (1,-1.25) {$n=3,\quad m=5$};
\draw[-{Latex[length=3mm]},thick,black!65] (3,0.75)--(6,0.75)
 node[midway,above,align=center] {Identify $u,v$}
 node[midway,below,align=center] {Delete the three dashed edges};
\node[font=\bfseries] at (8,2.35) {After: $G'$};
\draw[retained] (8,0) to[bend left=30] (8,1.5);
\draw[retained] (8,0) to[bend right=30] (8,1.5);
\node[vertex,label=below:{$z=\{u,v\}$}] at (8,0) {};
\node[vertex,label=above:{$w$}] at (8,1.5) {};
\node at (8,-1.25) {$n'=2,\quad m'=2$};
\end{tikzpicture}
\caption{An example of operation 1 with $t=3$. The vertices $u,v$
are identified into a single vertex $z$, and all three edges joining
$u$ to $v$ are deleted. The edges $uw$ and $vw$ are retained as two
distinct parallel edges between $z$ and $w$; they are not merged into
one edge. Thus the operation removes one vertex and three edges:
$n-n'=1$ and $m-m'=t=3$.}
\label{fig:parallel-edge-reduction}
\end{figure}
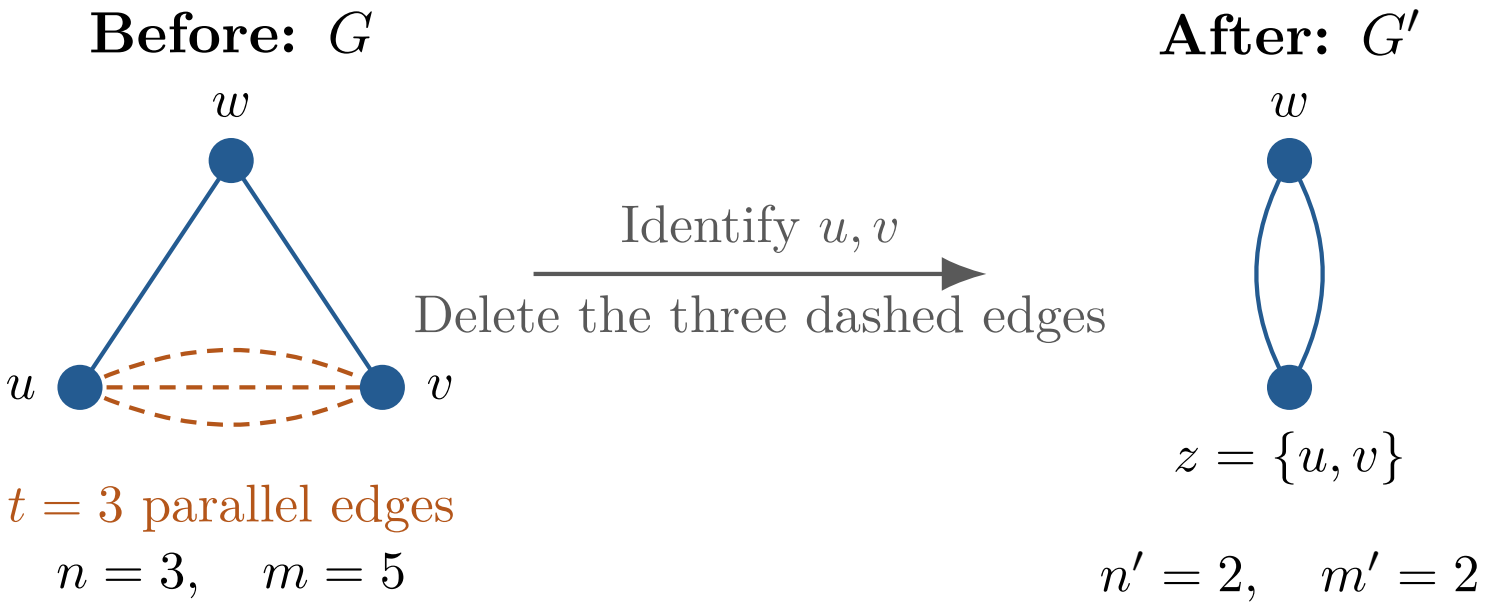

\begin{figure}[H]
\centering
\begin{tikzpicture}[x=1cm,y=1cm,font=\small,
 vertex/.style={circle,fill=opBlue,inner sep=3pt},
 retained/.style={thick,opBlue},
 removed/.style={thick,densely dashed,opOrange}]
\node[font=\bfseries] at (1,2.7) {Before: $G$};
\draw[removed] (0,0)--(2,0)--(1,1.3)--cycle;
\draw[retained] (0,0)--(1,-1.3)--(2,0);
\node[vertex,label=left:{$u$}] at (0,0) {};
\node[vertex,label=right:{$v$}] at (2,0) {};
\node[vertex,label=above:{$w$}] at (1,1.3) {};
\node[vertex,label=below:{$x$}] at (1,-1.3) {};
\node at (1,-2) {$n=4,\quad m=5$};
\draw[-{Latex[length=3mm]},thick,black!65] (3,0.3)--(6,0.3)
 node[midway,above] {Identify $u,v,w$}
 node[midway,below] {Delete the triangle edges};
\node[font=\bfseries] at (8,2.7) {After: $G'$};
\draw[retained] (8,1) to[bend left=25] (8,-1.3);
\draw[retained] (8,1) to[bend right=25] (8,-1.3);
\node[vertex,label=above:{$z=\{u,v,w\}$}] at (8,1) {};
\node[vertex,label=below:{$x$}] at (8,-1.3) {};
\node at (8,-2) {$n'=2,\quad m'=2$};
\end{tikzpicture}
\caption{An example of operation 2. The vertices $u,v,w$ of the
triangle are identified into a single vertex $z$, and the three
triangle edges (dashed) are deleted. The edges $ux$ and $vx$ are
retained as distinct parallel edges between $z$ and $x$.
Thus two vertices and three edges are removed:
$n-n'=2$ and $m-m'=3$.}
\label{fig:triangle-reduction}
\end{figure}
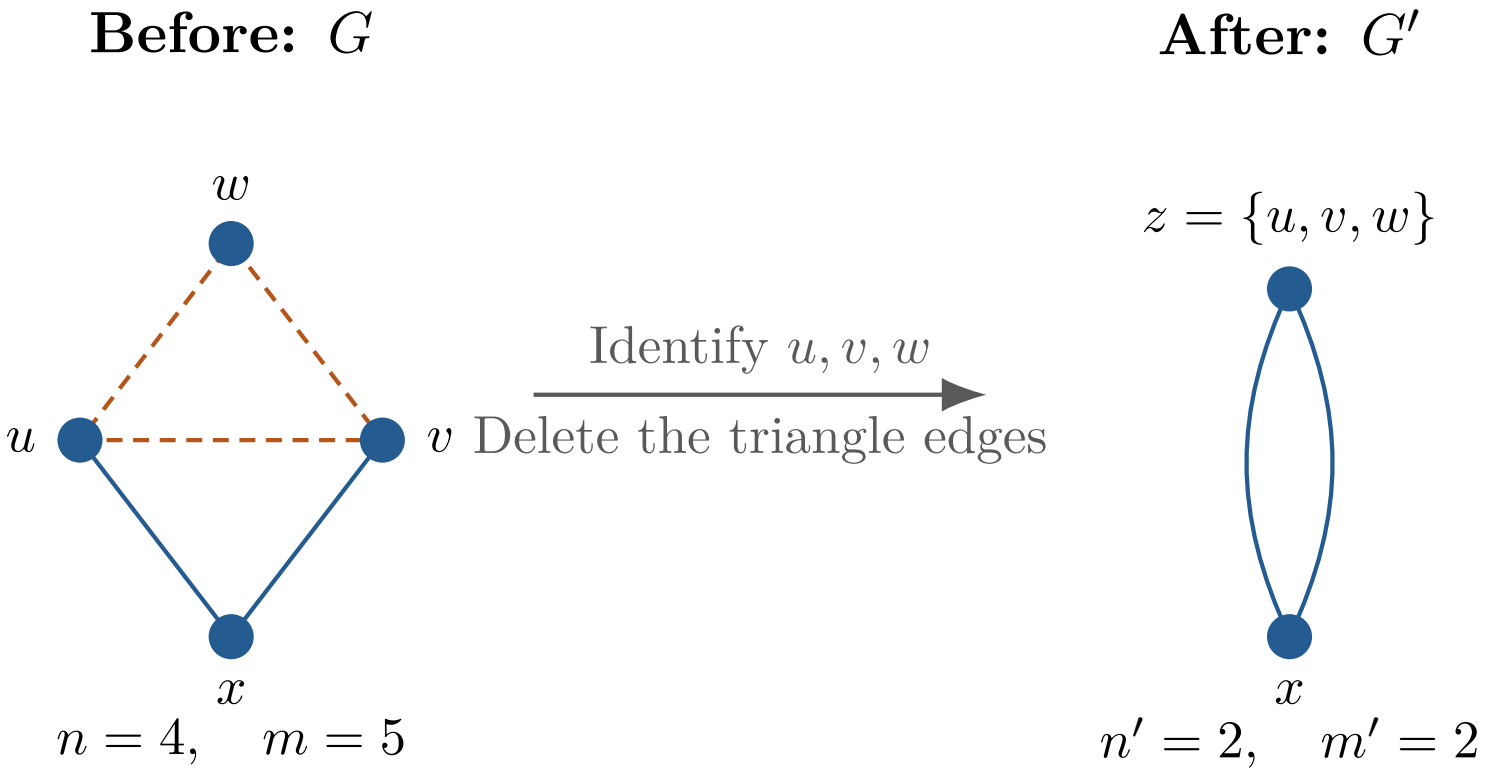

\begin{figure}[H]
\centering
\begin{tikzpicture}[x=1cm,y=1cm,font=\small,
 vertex/.style={circle,fill=opBlue,inner sep=3pt},
 retained/.style={thick,opBlue},
 removed/.style={thick,densely dashed,opOrange}]
\node[font=\bfseries] at (1,2.65) {Before: $G$};
\draw[retained] (0,1.5)--(2,1.5);
\draw[removed] (2,1.5)--(2,0)--(0,0)--(0,1.5);
\draw[retained] (0,1.5)--(-1,-1)--(2,0);
\node[vertex,label=above left:{$u$}] at (0,1.5) {};
\node[vertex,label=above right:{$v$}] at (2,1.5) {};
\node[vertex,label=below right:{$w$}] at (2,0) {};
\node[vertex,label=below left:{$x$}] at (0,0) {};
\node[vertex,label=below:{$y$}] at (-1,-1) {};
\node at (1,-1.8) {$n=5,\quad m=6$};
\draw[-{Latex[length=3mm]},thick,black!65] (3.1,0.8)--(6.1,0.8)
 node[midway,above,align=center] {Identify $u$ with $x$\\and $v$ with $w$}
 node[midway,below] {Delete $ux,vw,wx$};
\node[font=\bfseries] at (8.5,2.65) {After: $G'$};
\draw[retained] (7.3,1.5)--(9.7,1.5)--(8.5,-0.8)--cycle;
\node[vertex,label=above:{$U=\{u,x\}$}] at (7.3,1.5) {};
\node[vertex,label=above:{$W=\{v,w\}$}] at (9.7,1.5) {};
\node[vertex,label=below:{$y$}] at (8.5,-0.8) {};
\node at (8.5,-1.8) {$n'=3,\quad m'=3$};
\end{tikzpicture}
\caption{An example of operation 3 applied to the four-cycle
$u v w x u$ in $G=K_{2,3}$. Identify $u$ with $x$ to form $U$,
and $v$ with $w$ to form $W$. Delete the three dashed edges
$ux,vw,wx$, while retaining $uv$, which becomes $UW$.
The edges $uy$ and $wy$ become $Uy$ and $Wy$, respectively,
so the resulting graph is a triangle. Thus $n-n'=2$ and $m-m'=3$.}
\label{fig:four-cycle-reduction}
\end{figure}
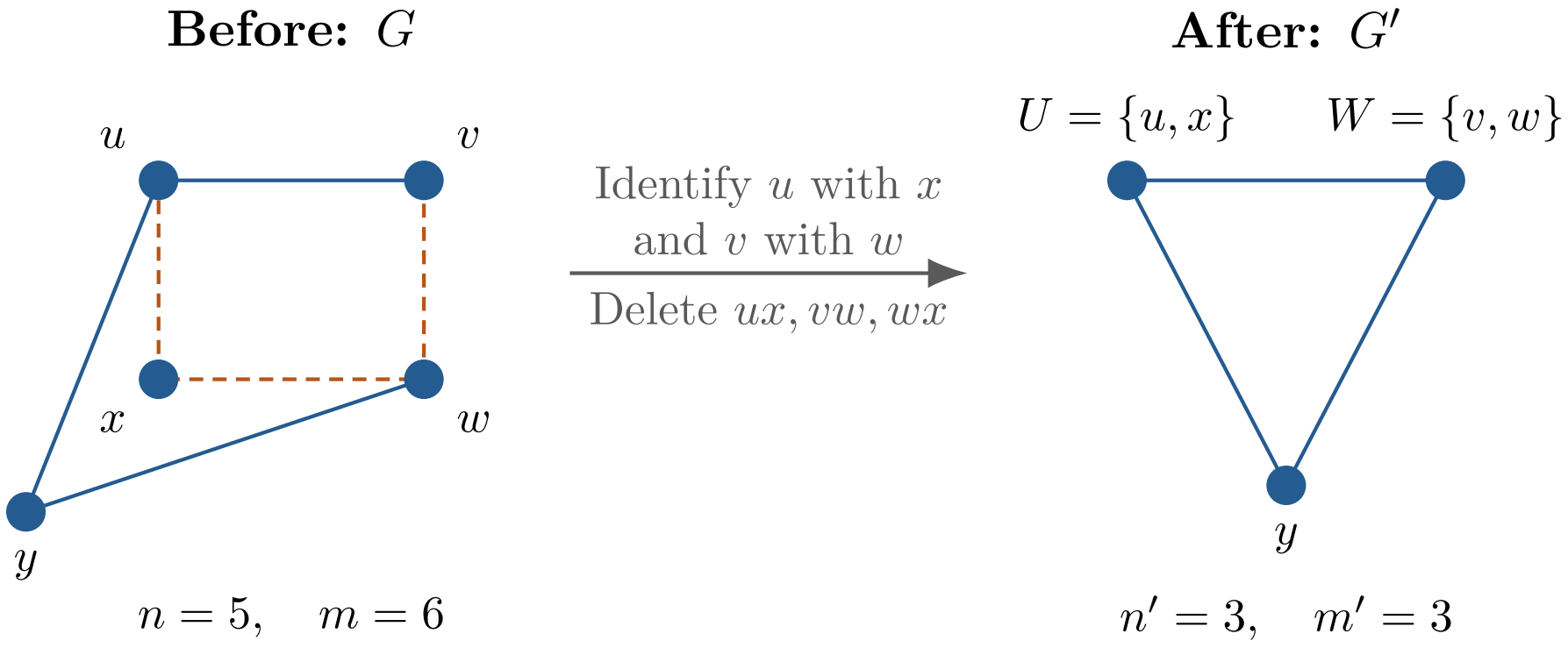

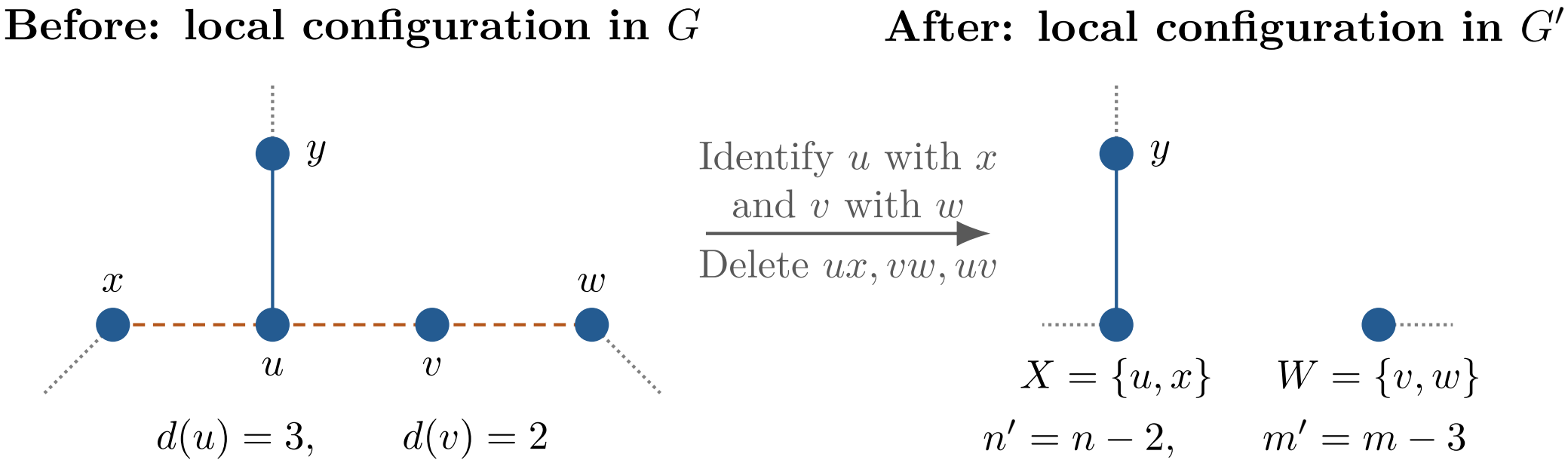
\begin{figure}[H]
\centering
\begin{tikzpicture}[x=1cm,y=1cm,font=\small,
 vertex/.style={circle,fill=opBlue,inner sep=3pt},
 retained/.style={thick,opBlue},
 removed/.style={thick,densely dashed,opOrange},
 outside/.style={densely dotted,thick,black!50}]
\node[font=\bfseries] at (1.6,2.6) {Before: local configuration in $G$};
\draw[removed] (-0.5,0)--(0.9,0)--(2.3,0)--(3.7,0);
\draw[retained] (0.9,0)--(0.9,1.5);
\draw[outside] (-0.5,0)--(-1.1,-0.6);
\draw[outside] (3.7,0)--(4.3,-0.6);
\draw[outside] (0.9,1.5)--(0.9,2.1);
\node[vertex,label=above:{$x$}] at (-0.5,0) {};
\node[vertex,label=below:{$u$}] at (0.9,0) {};
\node[vertex,label=below:{$v$}] at (2.3,0) {};
\node[vertex,label=above:{$w$}] at (3.7,0) {};
\node[vertex,label=right:{$y$}] at (0.9,1.5) {};
\node at (1.6,-1) {$d(u)=3,\qquad d(v)=2$};
\draw[-{Latex[length=3mm]},thick,black!65] (4.7,0.8)--(7.2,0.8)
 node[midway,above,align=center] {Identify $u$ with $x$\\and $v$ with $w$}
 node[midway,below] {Delete $ux,vw,uv$};
\node[font=\bfseries] at (9.25,2.6) {After: local configuration in $G'$};
\draw[retained] (8.3,0)--(8.3,1.5);
\draw[outside] (8.3,0)--(7.65,0);
\draw[outside] (10.6,0)--(11.25,0);
\draw[outside] (8.3,1.5)--(8.3,2.1);
\node[vertex,label=below:{$X=\{u,x\}$}] at (8.3,0) {};
\node[vertex,label=below:{$W=\{v,w\}$}] at (10.6,0) {};
\node[vertex,label=right:{$y$}] at (8.3,1.5) {};
\node at (9.25,-1) {$n'=n-2,\qquad m'=m-3$};
\end{tikzpicture}
\caption{Operation 4, shown locally. The neighbors of $u$ are
$v,x,y$, and the neighbors of $v$ are $u,w$. Identify $u$ with $x$
and $v$ with $w$, deleting the three dashed edges $ux,vw,uv$.
The retained edge $uy$ becomes $Xy$; the deleted edge $uv$ does
not produce an edge $XW$. Dotted extensions indicate connections
to the omitted remainder of the graph, not additional specified
edges. All other edges are retained with their endpoints updated.
The surrounding graph satisfies the hypotheses of operation 4;
the displayed local configuration is not intended as the entire graph.
Exactly two vertices and three edges are removed.}
\label{fig:degree-three-two-reduction}
\end{figure}

\begin{proof}[Proof of \Cref{lem:reductions}]
Operation~1 replaces two vertices by one and removes all $t$ edges between them. Operation~2 replaces three vertices by one and removes the three triangle edges. In Operations~3 and~4, each of two disjoint pairs is replaced by one vertex, so the vertex count drops by two. Operation~3 deletes $ux,vw,wx$, and Operation~4 deletes $ux,vw,uv$, so each removes exactly three edges. The pairs in Operation~4 are disjoint because $w=x$ or $w=y$ would create a triangle. Every edge with both endpoints in an identified set is among the deleted edges, so no loop is created. All other edges are counted with multiplicity, including any that become parallel. Thus $m-m'\geq\tfrac32(n-n')$ in each case.

To prove preservation of matching immunity, suppose $G'$ has a matching-cut coloring. Lift this coloring to $G$ by giving each vertex the color of its image. Both colors occur. Among retained edges, each original vertex has at most one crossing edge, since otherwise its image in $G'$ would have at least two. We check the deleted edges, modifying the lifted coloring in one case.

\begin{itemize}
    \item \emph{Operations 1 and 2.} Every deleted edge has its endpoints identified, so is monochromatic. Thus the lift is already a matching-cut coloring of $G$.

    \item \emph{Operation 3.} Let $U$ be the image of $u,x$ and $W$ the image of $v,w$. If $U,W$ have the same color, all deleted edges are monochromatic. Otherwise, the retained edge $uv$ crosses in $G'$, so no other retained edge at $U$ or $W$ crosses. Restoring $wx$ adds a crossing edge disjoint from $uv$, while $ux$ and $vw$ are monochromatic. Every original vertex still has at most one crossing edge.

    \item \emph{Operation 4.} Initially $u$ has the color of $x$, and $v$ has the color of $w$. There are a few cases to consider here.
    \begin{itemize}
        \item If $x,w$ have the same color, every deleted edge is monochromatic. Suppose they have different colors.
        \item If $y$ has the color of $x$, restoring $uv$ gives the only crossing edge at $u$ and at $v$; all other deleted edges are monochromatic, so the lift is a matching-cut coloring.
        \item It remains to consider the case in which $y$ has the color of $w$. The retained edge $uy$ crosses in $G'$, so no other retained crossing edge is incident with the image of $u,x$, or with $y$. Recolor $u$ to the color of $w$, leaving all other vertices unchanged. Now $uy$ and $uv$ are monochromatic and $ux$ crosses. The only crossing edge at $u$ is $ux$, and $x$ has no other crossing edge because its image in $G'$ was already incident with $uy$. At $y$ a crossing edge has been removed. At $v,w$, both $uv$ and $vw$ are monochromatic. All other edges are unaffected. Both colors remain present at $x$ and $w$.
    \end{itemize}
\end{itemize}

In every case we obtain a matching-cut coloring of $G$, a contradiction.
\end{proof}

\begin{lemma}[{\cite[Lemma~2.4]{bfp10}}]\label{lem:terminal}
Let $G$ be a loopless matching-immune multigraph to which none of the operations in Lemma~\ref{lem:reductions} applies. If $|V(G)|>1$, then $2|E(G)|\geq3|V(G)|$.
\end{lemma}
\begin{proof}
The graph is connected, since otherwise a component gives an empty matching cut. It has no degree-one vertex, whose singleton cut would be a matching cut. Therefore every vertex has degree at least two. The absence of the first three operations implies that $G$ is simple and has no triangles or four-cycles.

For a vertex $v$, let $t(v)$ be its number of degree-two neighbors. We claim that
\begin{equation}\label{eq:degree-two-neighbors}
 t(v)\leq d(v)-2.
\end{equation}
Otherwise, let $S$ consist of $v$ and all its degree-two neighbors. Each such neighbor $z$ has a second neighbor $z'$ outside $S$, since an edge between two neighbors of $v$ would form a triangle. These second neighbors are pairwise distinct, since a shared second neighbor would form a four-cycle through $v$. Also, $v$ has at most one neighbor outside $S$, and that neighbor cannot be any $z'$, since this would form a triangle. It follows that all edges leaving $S$ have disjoint endpoints. The set $S$ is proper because $t(v)\geq d(v)-1\geq1$ and some $z'$ lies outside it. Thus $\delta_G(S)$ is a matching cut, proving~\Cref{eq:degree-two-neighbors}.

Applying~\Cref{eq:degree-two-neighbors} to a degree-two vertex shows that no two degree-two vertices are adjacent. A degree-two vertex cannot have a degree-three neighbor either, since operation~4 would apply. Thus both neighbors of every degree-two vertex have degree at least four.

Assign to each vertex an initial charge equal to its degree. Along each edge joining a degree-two vertex to a vertex of degree at least four, transfer $1/2$ from the latter to the former. The total charge remains $2|E(G)|$. A degree-two vertex finishes with charge $3$, and a degree-three vertex retains charge $3$. A vertex of degree $d\geq4$ retains at least
\[
 d-\frac{t(v)}2\geq d-\frac{d-2}{2}=\frac d2+1\geq3.
\]
Every vertex therefore finishes with charge at least $3$, proving $2|E(G)| \geq 3|V(G)|$.
\end{proof}

\begin{proof}[Proof of Theorem~\ref{thm:immune-bound}]
Apply the operations in Lemma~\ref{lem:reductions} until none is available. Every operation decreases the number of vertices, so the process terminates at a loopless matching-immune multigraph $G_*$ with $n_*$ vertices and $m_*$ edges. Writing $m=|E(G)|$, summing the reduction inequalities gives $m-m_*\geq\tfrac32(n-n_*)$.

If $n_*=1$, then $m_*=0$ by looplessness, so $m\geq3(n-1)/2$. If $n_*>1$, Lemma~\ref{lem:terminal} gives $m_*\geq3n_*/2$, and consequently $m\geq3n/2$. In either case, integrality yields $m\geq\ceil{3(n-1)/2}$.
\end{proof}

\subsection{The graphs \texorpdfstring{\(A_k\)}{Ak} are \texorpdfstring{\(S\)-prime}{S-prime}}\label{app:Ak}
\begin{proof}[Proof of \Cref{thm:Ak}]
We prove by induction on $k$ that every injective grid realization of $A_k$ has all its vertices on one horizontal or vertical line. Translate any given realization $\varphi$ so that $\varphi(a)=(0,0)$. Each $x_i$ is adjacent to $a$, so it lies on exactly one coordinate axis and is not the origin. Distinct $x$-vertices on the same axis have different nonzero coordinates.

\textbf{Base case:} For $k=3$, the vertices $a,y_2$ have the three common neighbors $x_1,x_2,x_3$. If $x_1,x_2$ lie on the same axis, Observation~\ref{lem:common-neighbors}(1) forces $y_2$ onto that axis. Since $a,y_2$ are distinct, the same observation forces $x_3$ onto it as well. Otherwise, exchanging the coordinates if needed, write $\varphi(x_1)=(r,0)$ and $\varphi(x_2)=(0,s)$ with $r,s\ne0$. Their common neighbor $y_2$ must be at $(0,0)$ or $(r,s)$. The origin is occupied by $a$, so $\varphi(y_2)=(r,s)$. Now $x_3$, being adjacent to both $a$ and $y_2$, must occupy $(r,0)$ or $(0,s)$, contradicting injectivity. This proves the base case.

\textbf{Inductive step:} Let $k\geq4$ and assume the assertion for $A_{k-1}$.

\begin{itemize}
    \item \emph{Case 1: $x_1,x_2$ lie on the same axis.}
Their common neighbor $y_2$ lies on that axis by Observation~\ref{lem:common-neighbors}(1). Since $y_2\ne a$, we may add the edge $ay_2$ without violating the grid-realization condition. Delete $x_1,x_2$ and add this edge. The resulting graph is $A_{k-1}$ under the relabeling
\[
 a'=a,\qquad x'_1=y_2,\qquad
 x'_i=x_{i+1}\ (2\leq i\leq k-1),\qquad
 y'_i=y_{i+1}\ (2\leq i\leq k-2).
\]
In particular, its two end edges are $y_2y_3$ and $x_ky_{k-1}$, and its central edges are $ay_2$ and $ax_3,\ldots,ax_k$. This also holds when $k=4$, when the smaller graph has just one $y'$-vertex. The restricted realization is injective, so induction places all its vertices on a single coordinate line. That line contains the distinct points $a,y_2$, and is therefore the original axis containing $x_1,x_2$. Restoring these two vertices proves the assertion for $A_k$ in this case.

\item \emph{Case 2: $x_1,x_2$ lie on different axes.}
Exchange coordinates if necessary so that $\varphi(x_1)=(h_2,0)$ and $\varphi(x_2)=(0,v_2)$, where $h_2,v_2\ne0$. As in the base case, $\varphi(y_2)=(h_2,v_2)$.

For each $2\leq j\leq k-1$, let $p_j$ and $q_j$ be the largest indices at most $j$ of an $x$-vertex on the horizontal and vertical axes, respectively. Both exist because $x_1,x_2$ lie on different axes. Define $h_j,v_j$ by $\varphi(x_{p_j})=(h_j,0)$ and $\varphi(x_{q_j})=(0,v_j)$. We claim by induction on $j$ that
\begin{equation}\label{eq:invariant}
 \varphi(y_j)=(h_j,v_j)\qquad(2\leq j\leq k-1).
\end{equation}
\textbf{Base case:} The case $j=2$ was established above.

\textbf{Inductive step:} Suppose it holds for some $j\leq k-2$. If $\varphi(x_{j+1})=(t,0)$, then $t\ne h_j$ by injectivity, since $(h_j,0)$ is occupied by $x_{p_j}$ with $p_j\leq j$. Thus $x_{j+1}$ and $y_j$ differ in both coordinates. Their common neighbor $y_{j+1}$ must lie at $(h_j,0)$ or $(t,v_j)$ by Observation~\ref{lem:common-neighbors}(2). The first point is occupied, so $\varphi(y_{j+1})=(t,v_j)=(h_{j+1},v_{j+1})$. If instead $\varphi(x_{j+1})=(0,t)$, the analogous two possibilities are $(0,v_j)$ and $(h_j,t)$. The first is occupied by $x_{q_j}$, forcing the second and again proving \Cref{eq:invariant}.

Finally, $x_k$ is adjacent to both $a$ and $y_{k-1}$. By \Cref{eq:invariant}, their only possible common grid-neighbors are $(h_{k-1},0)$ and $(0,v_{k-1})$. These are already occupied by $x_{p_{k-1}}$ and $x_{q_{k-1}}$, whose indices are at most $k-1$. This contradicts injectivity, so Case~2 is impossible.
\end{itemize}

The induction proves that every injective grid realization is trivial. Lemma~\ref{lem:product-grid} gives $S$-primality, and Theorem~\ref{thm:grid-rigid} gives line rigidity.
\end{proof}

\section{A four-round implementation}\label{app:four-round-upper}

\begin{theorem}\label{thm:four-round-upper}
There is a deterministic algorithm that reconstructs every injective
placement of $n$ labeled points on the line in at most four rounds using
$11n/9+O(1)$ distance queries.
\end{theorem}

\begin{proof}
We run $K$ copies of the iteration in parallel, called \emph{groups}.
The count below specifies $K$ from $n$ before round~1. Each group has
its own star with centre $v$ and its own reserve pair $p,q$, with
$D=|pq|$. It chooses $u$, its root neighbour $x$, and its main path
as in Steps~A--C of \Cref{sec:upper-iteration}, without replacements.
If an extension passes, $w$ is the chosen leaf and $z$ is the other one.
If neither passes, the two remaining leaves $w,z$ are twins.
Write $t$ for the main closer. All ties are broken by label order.

Two changes give four rounds. First, every group also closes the child
path $r,x,u,v,z,p,q$. Its start $r$ is located, and all six edge
lengths are known after round~3. The assignment below uses these lengths,
the anchor coordinates and the auxiliary radii to choose a child closer
$T$ satisfying \Cref{cond:upper-anchor}--\Cref{cond:upper-closer} of \Cref{lem:upper-closing}. Since $T$ can
be chosen before $v$ is located, we can query $qT$ in round~4 together
with the main closing. By the lemma, the answer to $qT$ locates $q$ and
$T$. Second, auxiliary vertices are attached
in round~3, once the number of groups using each set of anchors is known.

Two reference labels $r,r'$, neither of them an anchor, fix the frame.
There are $K+22$ root neighbours at $r$ and $81$ disjoint sets of
$1458$ anchors each. By \Cref{lem:upper-closer-supply}, \Cref{cond:upper-anchor} excludes
at most $80$ anchors for a main path and at most $728$ for a child path.
At any anchor, at most $2186$ auxiliary vertices violate \Cref{cond:upper-radius} or \Cref{cond:upper-closer}
for either given path. \Cref{tab:four-rounds} gives the schedule.

\begin{table}[htbp]
\centering\small
\renewcommand{\arraystretch}{1.18}
\begin{tabular}{@{}c >{\raggedright\arraybackslash}p{.54\linewidth}
             >{\raggedright\arraybackslash}p{.30\linewidth}@{}}
\hline
Round & Queries & Then choose \\ \hline
1 & Query $rr'$, each anchor against $r$ and $r'$, each root neighbour
    against $r$, and the three spokes and $pq$ of each group.
  & In each group choose $u$ and assign a distinct $x$ (Steps~A and B). \\
2 & Query $xu$ in each group.
  & Choose the main path and $z$ (Step~C), and assign an anchor set. \\
3 & Query $zp$ in each group. At each anchor of a set serving $k\ge1$
    groups, query $\lceil k/729\rceil+2186$ fresh auxiliary vertices
    against that anchor.
  & Assign distinct closers, first to child paths, then to main paths. \\
4 & Query $wt$ if an extension passes or $vt$ otherwise, and query $qT$
    in every group. Query unused root neighbours against $r'$, unused
    auxiliary vertices against $r$, and remaining fresh labels against
    both $r$ and $r'$.
  & --- \\ \hline
\end{tabular}
\caption{The four rounds. All queries in a row are chosen before its
answers arrive.}\label{tab:four-rounds}
\end{table}

\emph{Choices.}
Step~B forbids at most $22$ root neighbours per group, two per forbidden
distance. At least $23$ remain for the last group, so distinct root
neighbours can be assigned. At most $80$ anchors violate \Cref{cond:upper-anchor} for a given main path, so one of
the $81$ sets has no such anchor. Assign the group
to that set. In a set serving $k$ groups, each child path has
at least $1458-728=730$ anchors satisfying \Cref{cond:upper-anchor}. At each of them at least
$\lceil k/729\rceil$ auxiliary vertices satisfy \Cref{cond:upper-radius} and \Cref{cond:upper-closer}.
Thus each child path has at least $k$ choices, and fewer than $k$ have
been taken when its turn comes. Each main path satisfies \Cref{cond:upper-anchor} at all
$1458$ anchors of its set, giving at least $1458\lceil k/729\rceil
\ge 2k$ choices, of which fewer than $2k$ have been taken.

\emph{Location.}
After round~1, every anchor is located from its distances to the two
references $r,r'$ by the two-anchor argument of \Cref{lem:two-anchors}.
The main closing locates its safe path and its closer $t$
(\Cref{lem:upper-safe,lem:upper-closing}), so $u$ and $v$ are located.
The child closing locates $q$ and $T$ by \Cref{lem:upper-closing}.
If $|vz|\ne D$, the path $v,z,p,q$ has distinct outer lengths and
located endpoints, so \Cref{lem:upper-safe} locates $z$ and $p$.
If $|vz|=D$, then $|uv|=D$ by Step~A. Since $u$ and $z$ are distinct,
$\pi(z)=2\pi(v)-\pi(u)$, and the distances to $z$ and $q$ locate $p$.
If an extension passed, $w$ is on the main path. Otherwise
$\pi(w)=2\pi(v)-\pi(z)$. The cleanup queries in round~4 locate all
remaining labels by the two-anchor argument of \Cref{lem:two-anchors}.

\emph{Count.}
A group uses nine labels (the star, the reserve pair, $x,t,T$) and
eleven queries (three spokes, $pq$, the attachments of $x,t,T$, the
joins $xu,zp$, and the two closings). The reference pair costs one
query, and each label outside the groups and the reference pair costs
two. The total is therefore
\[
  11K+1+2(n-9K-2)=\frac{11}{9}n+\frac79(n-9K)-3.
\]
A set serving $k\ge1$ groups receives at most $2k+W$ auxiliary vertices,
where $W=1456+1458\cdot2186$, since $1458\lceil k/729\rceil\le 2k+1456$.
Thus the groups and the rest of the structure use at most $9K+N_0$
labels, where $N_0=2+81\cdot1458+22+81W$. For $n\ge N_0+9$, take
$K=\lfloor(n-N_0)/9\rfloor$. Then $n-9K<N_0+9$, so the query count is
less than $\frac{11}{9}n+\frac79(N_0+9)$, with additive term about
$2\cdot10^8$. For $2\le n<N_0+9$, the one-round algorithm using
$2n-3$ queries stays within the same bound. For $n=1$, no query is needed.
\end{proof}

\end{document}